\documentclass{aa} 

\usepackage[T1]{fontenc}
\usepackage{lmodern}
\usepackage{amsmath}
\usepackage{natbib}

\usepackage[varg]{txfonts}
\usepackage{color}
\usepackage{url}

\usepackage{soul}

\usepackage{hyperref}
\usepackage{amssymb}
\usepackage{afterpage}

\usepackage{graphicx}
\usepackage{subcaption}
\setcitestyle{citesep={,}}

\def\jcap{JCAP}
\def\araa{ARA\&A}             
\def\apj{ApJ}                 
\def\apjl{ApJ}                
\def\apjs{ApJS}               
\def\aap{A\&A}                
\def\mnras{MNRAS}             
\def\prl{Phys.~Rev.~Lett.}    
\def\pasp{PASP}               

\def\physrep{Phys.~Rep.}      

\begin{document}

\title{Signatures of scale-free dynamics in blazar gamma-ray flares}

\authorrunning{Dmitry Prokhorov et al.}
\titlerunning{Scale-free dynamics in blazar flares}

\author{\fontsize{11.0}{13.0}\selectfont{
        Dmitry Prokhorov\inst{\ref{WU}} \thanks{Email: phdmitry@gmail.com}\and Leonard Pfeiffer\inst{\ref{WU}}\and Sara Buson\inst{\ref{WU}, \ref{DESY}}
}
}
\institute{
Julius-Maximilians-Universit\"at W\"urzburg, Fakultät f\"ur Physik und Astronomie, Institut f\"ur Theoretische Physik und Astrophysik, \\ Lehrstuhl f\"ur Astronomie,  Emil-Fischer-Str. 31, D-97074 W\"urzburg, Germany\label{WU}
\and
Deutsches Elektronen-Synchrotron DESY, Platanenallee 6, 15738 Zeuthen, Germany\label{DESY}}

\abstract
{Blazars are the most populated class of GeV $\gamma$-ray sources.
The $\gamma$-ray light curves of blazars exhibit multiple structures that in most cases appear to be
randomly distributed. It is important to study these highly complex light curves to provide insight into the
physical origins of this irregular behavior.}
{The \textit{Fermi}-LAT light-curve repository provides valuable data for studying the complexity of blazar signals. This paper
uses these light curves to parametrically characterize flares, and it systematically studies the distributions
of the extracted parameters.}
{The recursive temporal segmentation of these light curves results in a catalog of hierarchically
augmented \textit{Fermi}-LAT flares.
This study investigates whether the observed distributions of the parameters are consistent with theoretically motivated expectations.}
{The distributions of flare duration and waiting time derived from a large sample of blazars appear to follow hard power laws, consistent with scale-invariant behavior.
This behavior may be analogous to self-organized criticality, with flares emerging naturally as distinct structures. This perspective helps us to explain why their timing and evolution are difficult to predict.
The hierarchical analysis of the $\gamma$-ray flaring activity of the blazar TXS 0506+056 quantifies the probability of an association between the bright flare and the neutrino event IC170922A. This study provides public access to the catalog of blazar flares. 
}
{}

\keywords{Gamma rays: general -- Galaxies: active, jets -- Turbulence}

\maketitle

\section{Introduction}

The temporal variability of blazars is a research topic that constantly attracts attention through the large amount of collected data \citep[e.g.,][]{Ulrich1997, Ackermann2011, Cerruti2025}.
Numerous multiwavelength observation campaigns have been performed to study the flux evolution of blazars in time \citep[e.g.,][]{Blazejowski2005, Vercellone2009, IceCube2018}.
Despite these efforts, the interplay between randomness and temporal structure in blazar emission remains an open and active area of investigation \citep[e.g.,][]{Bhatta2020, Burd2021, Ostapenko2021MNRAS}.
The unpredictable nature of the flux hinders the forecasting of $\gamma$-ray emission from blazars based on their ongoing emission state.

Blazars are a type of very luminous active galactic nuclei (AGNs) in which one of the relativistic jets is pointed almost directly at an observer. 
Blazar emission is generally attributed to relativistic jets \citep[for a review, see][]{Urry1995, Hovatta2019}.
Blazars, like all AGNs, are thought to be powered by material accreting onto a supermassive black hole
(SMBH) in the core of the host galaxy.
Thus, the presence of an SMBH and a relativistic jet aligned with the line of sight distinguishes blazars from other $\gamma$-ray sources.
Blazars are commonly divided into two subclasses: (i) BL Lac sources, and (ii) flat-spectrum radio quasars (FSRQs). The former 
have harder $\gamma$-ray spectra and lower luminosities \citep[e.g.,][]{Ghisellini2009, Ghisellini2017}.
The weaker jets of the BL Lac sources are thought to originate from weaker accretion disks, and an evolutionary model
suggested that FSRQs evolve into BL Lacs as their accretion disks weaken over time \citep[e.g.,][]{Boettcher2002a, Oukacha2025}.
Understanding how the complex behavior of the $\gamma$-ray emission from blazars arises from the perspective of statistical physics warrants a systematic analysis of their light curves.

It is widely accepted that blazar $\gamma$-ray light curves exhibit flares, which are temporal enhancements in their fluxes
\citep[e.g.,][]{Boettcher2002b, Abdo2010}.
Such flares can be extreme, with fluxes exceeding steady-state levels by more than an order
of magnitude \citep[e.g.,][]{Vercellone2011, Nalewajko2013}.
It remains unknown whether the steady state is a superposition of fainter flares \citep[e.g.,][]{Resconi2009}, which are unresolved individually due to instrumental sensitivity, or is truly non-variable emission.
A study of a particular high-flux blazar provides a set of flares; however, a study of many blazars guaranties an increase
in statistics. The following rationale motivates broadening the study of a particular blazar to a large blazar sample. 
Even in the case of one blazar, flares originate from different emitting regions, so-called blobs (also referred to as zones), each with its own size
and speed \citep[e.g.,][]{Graff2008, Liu2023}. As a consequence, a study of many blazars encompasses a larger population of blobs in distinct blazars.
Although all blobs within a population are different, their formation and evolution proceed 
in similar physical systems, involving an SMBH, an accretion disk, and jets. Gamma-ray emission from blobs that form and evolve 
in a relatively well-defined manner can exhibit ordering phenomena.

Blazar flares arise from energy released by accretion onto an SMBH
within dissipative thermodynamically open jet systems that can exhibit dynamically
complex states \citep[for a review, see][]{Cross1993}.
A similar complex behavior is seen in the forest-fire model \citep[][]{Bak1990, Drossel1992} of self-organized criticality \citep[SOC;][]{Bak}, in which small-scale processes such as tree growth and fire propagation give rise to scale-invariant system-spanning events.
In this framework, blazar flares may be interpreted as emergent structures arising from local dynamics in the jet plasma, analogous to SOC.

A study by \citet[][]{Peng2023} analyzed $\gamma$-ray flares from the individual FSRQ blazar 3C 454.3 using \textit{Fermi}-LAT. The authors found a strong positive correlation between the duration and the energy fluence, alongside power-law distributions for the occurrence frequencies of fluence, duration, and waiting time. The authors interpreted these findings as direct signatures of SOC. The reported energy-duration correlation is similar to the eight published relations in various astrophysical systems compiled by \citet[][]{Aschwanden1}. Consistently, the reported power-law scaling for the energy fluence distribution matches those observed in 18 astrophysical phenomena \citep[see][]{Aschwanden2}. The ubiquity of the correlation and scaling laws might imply that a universal physical mechanism driven by SOC governs the energy dissipation across vastly different flaring events, spanning GRBs, solar flares, stellar flares, and blazar flares.

However, relativistic boosting scales flare duration and waiting time much less strongly than energy fluence, making the latter much more difficult to constrain in population studies of blazars due to its intrinsic scatter. Beyond these population-wide effects, the choice of a dynamic range determines the physical regimes being probed. In the waiting-time distribution of the FSRQ population studied by \citet[][]{Pacciani2022}, the inclusion of short waiting times might extend the analysis into a regime that falls below the critical threshold of SOC and is governed by other processes.
Analogous to sub-threshold driving dynamics in a classic sandpile scenario \citep[][]{Bak}, this low-value regime can be dominated by localized energy injection rather than global avalanche dissipation, thereby obscuring the scale-free power-law signature.

For this study, the blazar $\gamma$-ray light curves recorded by \textit{Fermi}-LAT provide data that are ordered in time.
A grouping procedure based on Bayesian blocks \citep[][]{Scargle2013} enabled us to identify structures (flares) in these data
by differentiating flux levels during flaring and quiescent states. Recursive application of the grouping procedure revealed subflares within the identified flares in a hierarchical arrangement. To statistically quantify each flare,
we defined a number of characteristics, determined their values from the data, and list them in a catalog. 
The systematic analysis of these characteristics is the ultimate goal of this paper.

\section{Context for the emergent behavior}

In classical SOC, event sizes, durations, and waiting times often follow power laws, reflecting scale
invariance such that small and large events can occur at all timescales.
Durations and waiting times thus span many scales, with short intervals common, but very long intervals also possible.
However, in some real systems (e.g., solar flares), the event-size distribution may be better described by log-normal statistics, while durations and waiting times still follow a
power law \citep[][]{Wheatland, Verbeeck}. 
This suggests that different observables may encode different aspects of the underlying dynamics, potentially including multiplicative interactions during event evolution.
Emergent behavior in this sense refers to macroscopic collective dynamics arising from many interacting components, none of which solely determines the final outcome, with effects that can compound in a nonlinear manner.
For a review of the application of SOC in astrophysics, see \citet[][]{Aschwanden}.

Randomness occurs in different types, of which wild and slow types of randomness are
particularly important for complex systems ~\citep[his full system includes
seven types]{Mandelbrot1998}.
Wild randomness generates large, catastrophic events, which Mandelbrot termed ``Noah Effects''
\citep[][]{Mandelbrot1968}, occurring with non-negligible probability and exhibiting infinite variance. For a probability density function (PDF) that follows a power law $P(x)\propto x^{-\alpha}$, the variance diverges if $\alpha<3$. In this case, the distribution's fat
tail implies that extreme values are not merely possible but an inherent part of the system.
By contrast, slow randomness, exemplified by a log-normal distribution, is a regime with finite moments.
In the tail of this distribution, extreme outliers
arising from distinct physical mechanisms, the so-called dragon-king events \citep[][]{Sornette2004}, may become more clearly manifested.

\section{Data and method}

The over-a-decade-long program of \textit{Fermi}-LAT has enabled the regular monitoring of thousands of variable, transient,
and steady-state $\gamma$-ray sources. 
A large field of view and operation in an all-sky scanning survey mode, resulting in
nearly complete sky coverage approximately every three hours, are the key capabilities of \textit{Fermi}-LAT, which makes it
well suited for source monitoring \citep[][]{Atwood2009}.

The \textit{Fermi}-LAT light-curve repository \citep[LCR;][]{LCR2023}\footnote{\url{https://fermi.gsfc.nasa.gov/ssc/data/access/lat/LightCurveRepository/}} is a publicly available database that is continuously updated.
The LCR provides publication-quality light curves binned on timescales of 3 days, 7 days, and 30 days for 1525 sources, showing temporal variability with a chance lower than 1\% of being steady in 
the 10-year \textit{Fermi}-LAT source catalog \citep[4FGL-DR2;][]{4FGL2020, Ballet2020}.
These light curves are the product of a full likelihood analysis that
models the sources and the surrounding regions and provides fluxes in the 100 MeV–100 GeV energy range for each time bin, using a minimum detection threshold of a test statistic \citep[][]{Mattox96} greater than or equal to 4 per bin. This work uses the 7-day light curves as a reference dataset for most of the analysis and the 3-day light curves to study the multi-scale behavior of $\gamma$-ray flares. The vast majority of the repository sample consists of blazars, comprising approximately 93\% of the total, including 572 sources associated with FSRQs, 477 with BL Lac objects, and 364 classified as blazar candidates of uncertain type.
This work focuses on blazars and also considers other AGNs, including radio galaxies such as IC 310 and NGC 1275, narrow-line Seyfert 1 galaxies such as SBS 0846+513 and PMN J0948+0022, and compact steep-spectrum objects such as 3C 138 and 3C 380. The variability of these AGNs can also be modeled as emission from blobs \citep[][]{2017IC310, DAmmando, Gulati}. This work excludes sources associated with variable Galactic binaries, pulsars, and pulsar wind nebulae. It uses light curves derived from data collected between 2008-08-04 and 2025-06-23.

\begin{figure*}[htbp]
    \sidecaption
    \includegraphics[width=14.5cm]{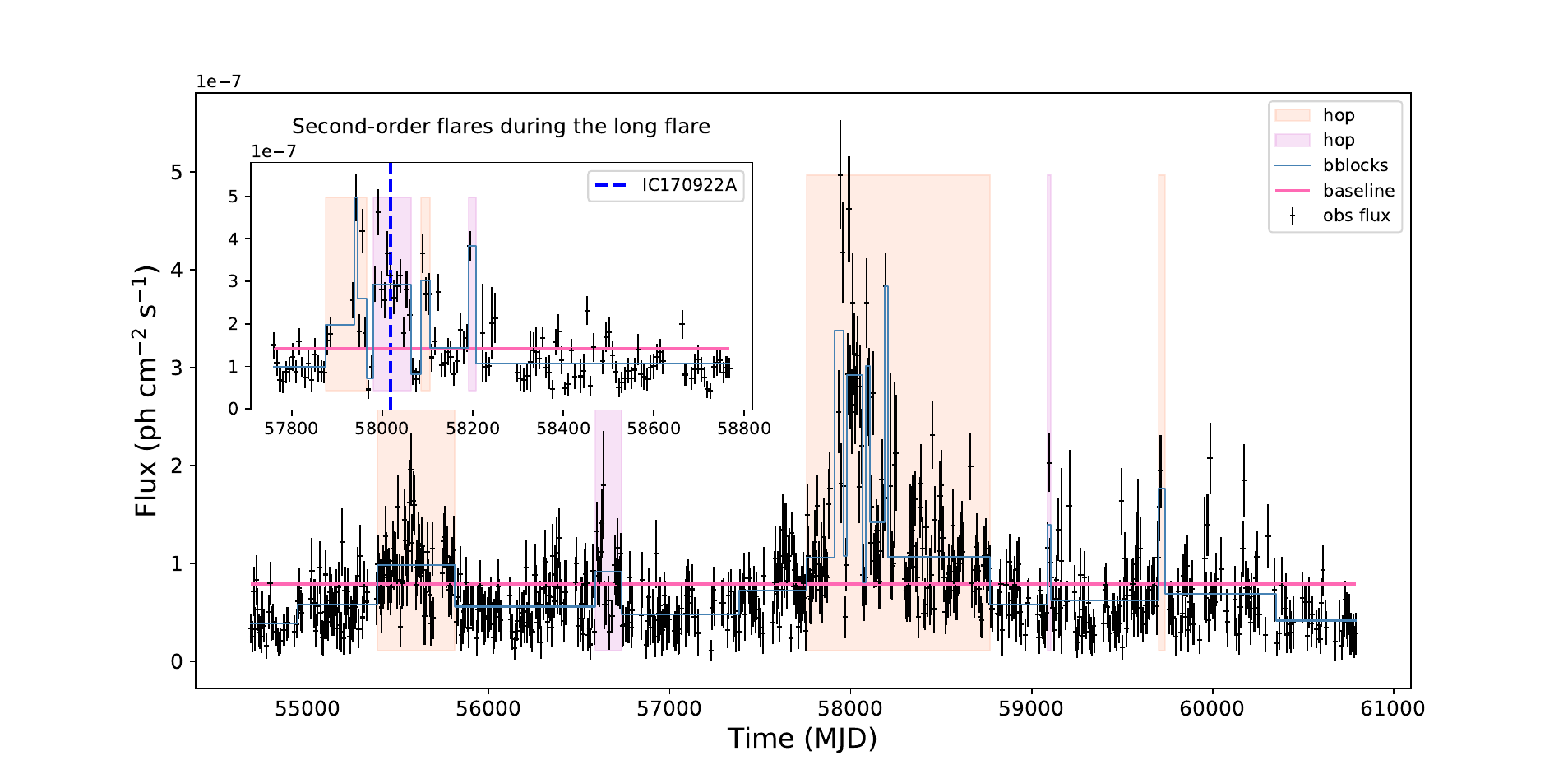}
        \caption{\textit{Main panel}: Search for first-order flares in the full dataset. \textit{Inset}: Search for second-order flares during the TXS 0506+056 $\gamma$-ray flare, coincident with the IC170922A neutrino event. Both views use color to denote flares (hop groups) and include Bayesian blocks and baselines.}
        \label{fig:secondorderFlare}
\end{figure*}

There are known caveats that need to be taken into account before
proceeding with an analysis of structures in light curves \citep[][]{LCR2023}.
Among those, in the LCR, some erroneously high flux values during periods
of low exposure, often associated with very small uncertainties, have been found for several sources.
In addition, a review of the LCR fit results for the first fourteen years of mission data \citep[][]{LCR2023}  shows that the analyses for 0.7\% of time bins, for all sources, did not converge when the spectral indices were held fixed, and that $\sim$35\% did 
not converge when the spectral indices were free to vary. Furthermore, contamination by the proximity of the quiescent Sun 
has not been accounted for in the LCR. To mitigate these caveats in the LCR data, this work uses light curves obtained with fixed spectral indices and introduces a set of parameter cuts, which we verified ensured that no anomalies
appeared in the light curves. These cuts include:
(i) the ratio of the $\gamma$-ray flux to its uncertainty is less than 100;
(ii) the maximum flux value is less than $5.0\times10^{-5}$ ph~cm$^{-2}$~s$^{-1}$, however, guaranteeing the inclusion of essentially all physically reasonable values; and 
(iii) the distance between the Sun and the target source is greater than 25 degrees.
In addition to excluding the 0.5-degree solar disk, the latter cut effectively reduced the impact of solar extended emission, which decreases as $\propto 1/\theta$ with elongation angle $\theta$ from the Sun \citep[][]{Sun2011}, within
the region of interest around the target source. For access to the cleaned light curves, see the Data availability statement.

The process of finding flares in the data uses a time-domain algorithm for detecting localized structures, called
the Bayesian blocks. The output of this algorithm is the most likely segmentation of the data into time intervals during which 
the $\gamma$-ray fluxes have a fixed value without statistically significant variations. The concept of Bayesian blocks aims to 
approximate the data as part-wise constant and to find the optimal number of segments, called blocks, and their
locations \citep[][]{Scargle2013}. 
Bayesian blocks provide a partition into variable-width blocks, with each block defined by its boundary change points.
This algorithm introduces
an objective way of achieving optimal binning.
The performance of the Bayesian blocks method is typically better in intervals of higher photon density, where change points are more tightly constrained by the data.
For this reason, blazar flares constitute suitable targets for studies employing Bayesian blocks, which have previously been applied to analyses of variability in $\gamma$-ray emission from
blazars \citep[e.g.,][]{Yoshida2023, Cerruti2025}. This work uses the \texttt{PYTHON} module
for computing Bayesian blocks\footnote{\url{https://github.com/swagner-astro/lightcurves}} \citep[]{Wagner2022}.
The application of the Bayesian-block algorithm to each of the selected LCR $\gamma$-ray light curves,
with a false alarm probability $p = 0.05$ \citep[e.g.,][]{Yoshida2023}, yielded change points. 
The method of flare recognition based on a Bayesian-block
segmentation, following \citet[][]{Meyer2019} and \citet{Wagner2022}, introduces a characteristic baseline that represents the average flux.
If the flux values at the two outer edges of a temporal structure consisting of Bayesian blocks are below the characteristic baseline and
the flux rises above it in between, the structure (or a so-called hop group \citep[][]{Meyer2019}) corresponds to a flare.
This procedure excludes temporal structures at the very beginning or end of the analyzed time range, specifically, those 
where the start or end of a flare falls outside the boundaries of the \textit{Fermi}-LAT data used in this work.

Specifically, the term first-order flares refers to the temporal structures described in the previous paragraph.
In many cases, first-order flares show fine substructures. The presence of such substructures requires 
additional treatment, given that any flare should ideally have only one flux-rising interval and one flux-falling interval. 
Therefore, a first-order flare containing multiple rising parts is likely to be composite. 
After discarding the excess flux during subflares, the remaining flux structure of the first-order
flare conforms more closely to a single rise-and-fall pattern. This justifies searching for structural features
during first-order flares. This work introduces a recursive approach, finding second-order flares within
the time boundaries of first-order flares, third-order flares within the boundaries of second-order flares, and so on. 
At each step of the recursion, the baseline moves to a higher flux level, singling out higher-flux peaks.
Flares of all orders found using this recursive approach present hierarchically augmented
\textit{Fermi}-LAT flares.
The total number of flares detected using this method on $\gamma$-ray light curves of the selected sources includes 2492 first-order, 944 second-order, 157 third-order, and 5 fourth-order flares.
These flares provide a large sample, allowing for a systematic analysis of characteristic parameters.

Figure \ref{fig:secondorderFlare} shows an example of flare detection in the $\gamma$-ray light curve of the blazar TXS 0506+056.
The main panel illustrates the search for first-order flares. The zoomed inset illustrates the search for second-order flares during the longest first-order flare present in the main panel.
In this figure, the time is given in Modified Julian Date (MJD).

When comparing the combination of Bayesian blocks and the hop method that was used to handle segmentation and cluster blocks into flares, respectively \citep[][]{Meyer2019, Wagner2022} with conventional uniform binning and the half-peak flux definition of a flare \citep[][]{Nalewajko2013}, the preference depends on the scientific goal: capturing the statistically complete physical system versus isolating bright peaks. The former is preferred when studying population-wide dynamics, as in this study, whereas the latter is highly effective for studying bright phases of flares and constraining the size of emission regions.

\section{Parametric characterization of flares}

This work introduces a set of parameters to characterize flares that ensure clarity, consistency, and completeness by providing unambiguous information, using uniform terminology throughout the catalog, and including all necessary elements. This section describes these parameters, with additional details on those less frequently discussed in the literature. For access to the catalog of blazar flares, see the Data availability statement.

The parameters estimated from the LCR in this paper and
cataloged here include the following list.

(i) Source 4FGL name: It provides the name of the source in which the flare occurs, as listed in the \textit{Fermi}-LAT 4FGL catalog.

(ii) Blazar subclass: Classification of the source in the \textit{Fermi}-LAT 4LAC catalog \citep[][]{4LAC} as a BL Lac or FSRQ.

(iii) Redshift: The redshift as listed in the \textit{Fermi}-LAT 4LAC catalog, if known.

(iv) Flare order number: Assigned through recursive application of the Bayesian-block grouping procedure, with the order corresponding to the recursion number.

(v) Start time: The Bayesian-block grouping procedure provides the flare's start time in MET.

(vi) Stop time: The Bayesian-block grouping procedure provides the flare's stop time in MET.

(vii) Duration: The duration of a flare, given as the difference between its stop and start times in seconds.

(viii) Quality: This parameter quantifies the fraction of the flare’s total duration during which significant emission 
is present (test statistic > 4 per time bin). A value below 0.5 for a first-order flare terminates the search for second-order flares.

(ix) Waiting time: This parameter measures the time elapsed since the previous flare from the same source and applies to first-order flares.
If no previous flare exists, this field is left empty.

(x) Hierarchical index: This parameter quantifies the probability that the flare occurs by chance within the temporal window of
a previous-order flare from the same source, effectively making it a flare of that previous order. The ratio of the total duration of all previous-order flares to the duration of the entire observational time range defines this parameter.

(xi) Fluence: The fluence is the integrated flux computed during the flare. 
For the first-order flares, this work assumes that fainter, individually undetected flares compose the steady state above which the flares occur, with the steady state exhibiting approximately zero flux.
For flares of higher orders, the fluence of each flare excludes contributions from flares of
the previous or next orders, avoiding double accounting. The fluence of first-order flares excludes contributions from flares of higher orders.
For flares of a given order, the analysis reports the fluence computed using the average flux over the flare's duration with contributions from other orders removed.

(xii) Fluence uncertainty: The uncertainty in the flare fluence, computed via uncertainty propagation and accounting for the hierarchical structure used in the fluence estimation.

(xiii) Cap-to-stem ratio: This parameter represents the ratio of the fluence of higher-order flares (cap) that start during a given flare to the fluence of that flare (stem).

(xiv) Uncertainty in the cap-to-stem ratio: The uncertainty of the cap-to-stem ratio, computed using uncertainty propagation.

(xv) Asymmetry parameter: This parameter quantifies the relative durations of the flux-rise and flux-decay phases of a flare.
The turnover point marks the time at which the fluence accumulated from the onset of the flare reaches
half of the total hierarchically summed fluence of the flare. The asymmetry parameter equals the half-fluence time normalized by the flare duration.
For example, if a flare has significantly higher fluxes at early times and remains detectable at later times, it exhibits a short flux-rising time and a long flux-falling time.
The advantage of this definition is that it does not require any assumption on the flare's temporal profile. In the textbook case of single-peaked flares with exponential rise and decay profiles, the normalized half-fluence time is a monotonic function of the ratio of rise and decay timescales.

(xvi) Number of flares of the next order in 7-day binning: This parameter counts how many flares of the next hierarchical order occur within the time span of a given flare, using 7-day binning to detect them.

(xvii) Number of flares of the next order in 3-day binning: This parameter shows how many flares of the next hierarchical order (detected using 3-day binning) occur within the duration of a flare identified using 7-day binning. 
The start and stop times of the flare in 7-day binning differ from those in 3-day binning unless both correspond to a number of daily bins that is a multiple of 21.
Only 3-day bins that wholly belong to the given flare feed into this parameter.

(xviii) Multi-scale parameter: This parameter equals 1 if the number of flares of the next order in 3-day binning is larger
than the number of flares in 7-day binning. Otherwise, it equals 0.

In addition to the first eighteen parameters, the catalog includes parameters that are less commonly used in the literature. These parameters quantify the presence of extreme events during a flare, the association of a flare with a flare cluster, and the temporal arrangement of fluxes within a flare.

\begin{figure*}[htbp]
    \begin{subfigure}[htbp]{0.33\textwidth}
        \centering
        \includegraphics[width=\textwidth]{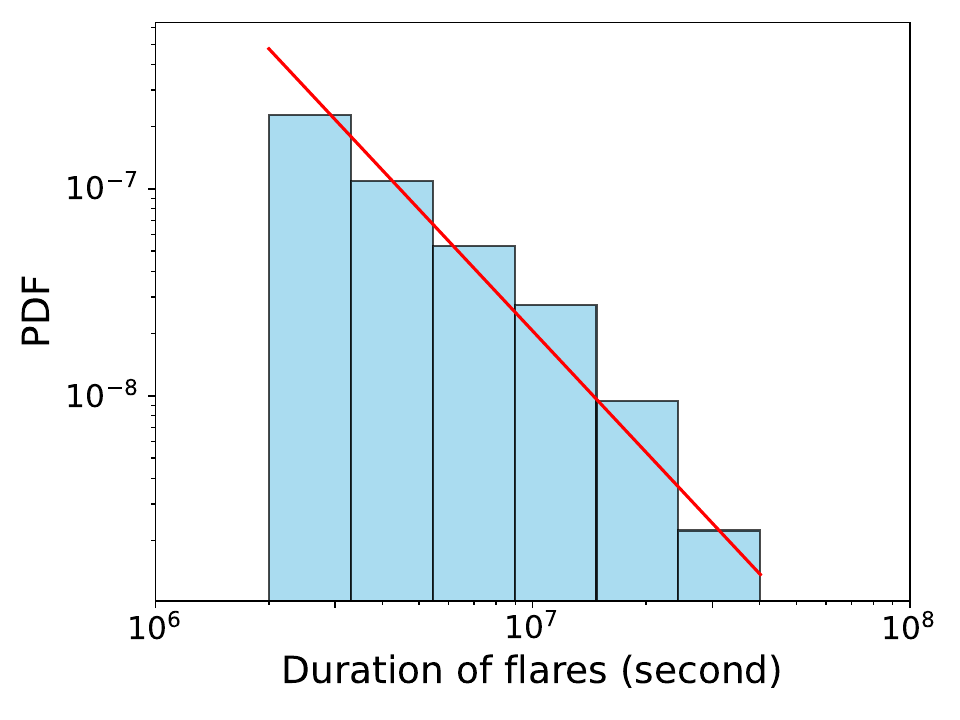}
    \end{subfigure}\hfill
    \begin{subfigure}[htbp]{0.33\textwidth}
        \centering
        \includegraphics[width=\textwidth]{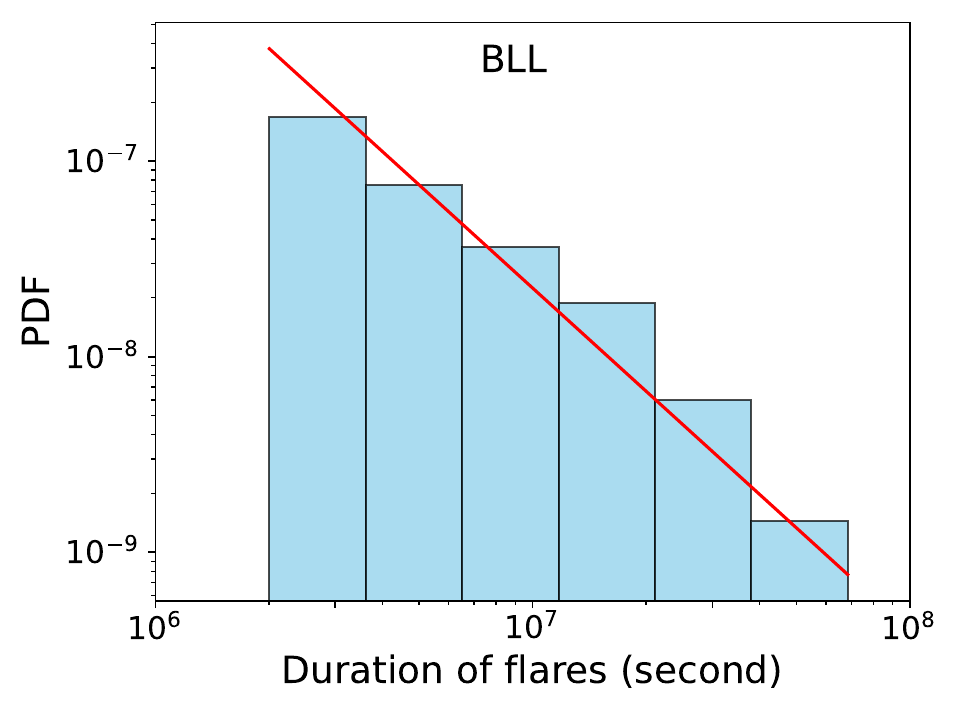}
    \end{subfigure}\hfill
    \begin{subfigure}[htbp]{0.33\textwidth}
        \centering
        \includegraphics[width=\textwidth]{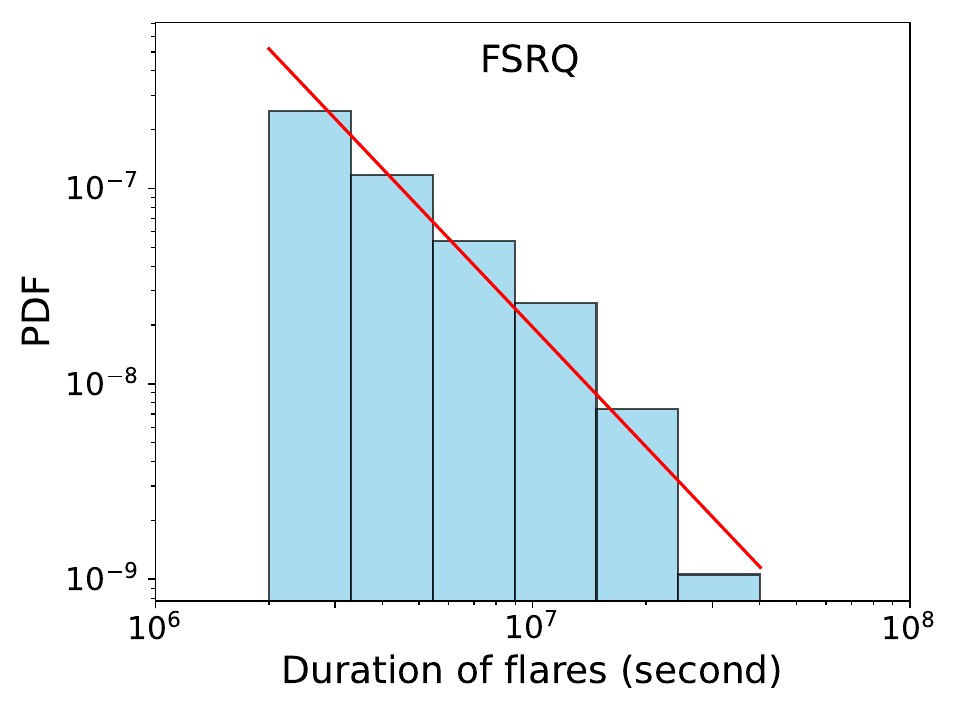}
    \end{subfigure}
    \caption{Duration distribution of flares for all $\gamma$-ray blazars with known redshifts (\textit{left}), for those identified as or associated with BL Lacs (\textit{middle}), and for those identified as or associated with FSRQs (\textit{right}).}
    \label{fig:fig1}
\end{figure*}

\begin{figure*}[htbp]
    \begin{subfigure}[htbp]{0.33\textwidth}
        \centering
        \includegraphics[width=\textwidth]{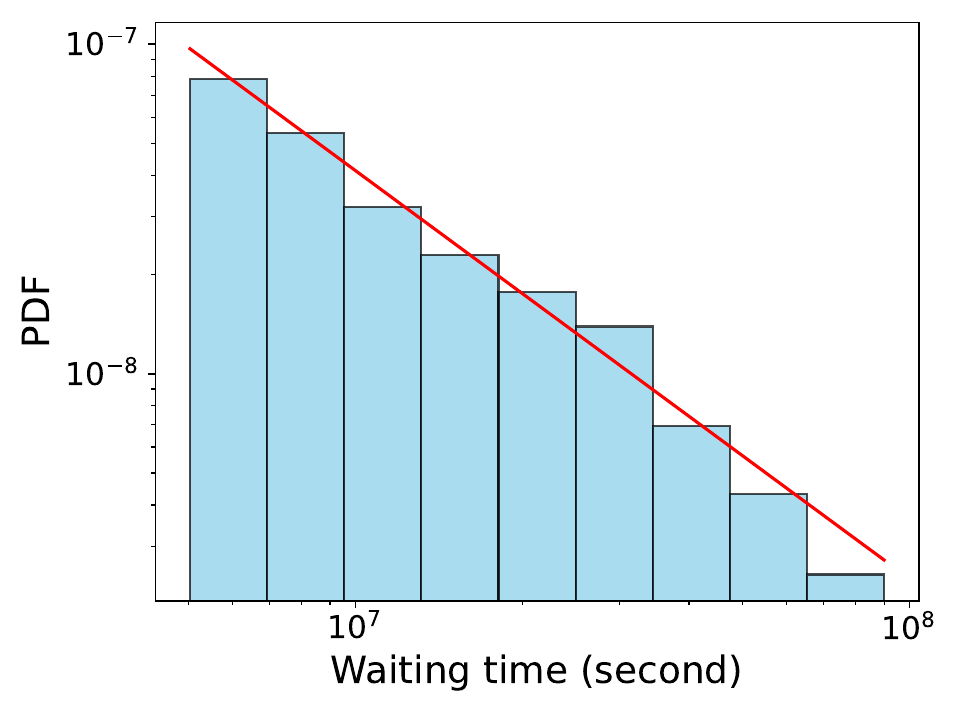}
    \end{subfigure}\hfill
    \begin{subfigure}[htbp]{0.33\textwidth}
        \centering
        \includegraphics[width=\textwidth]{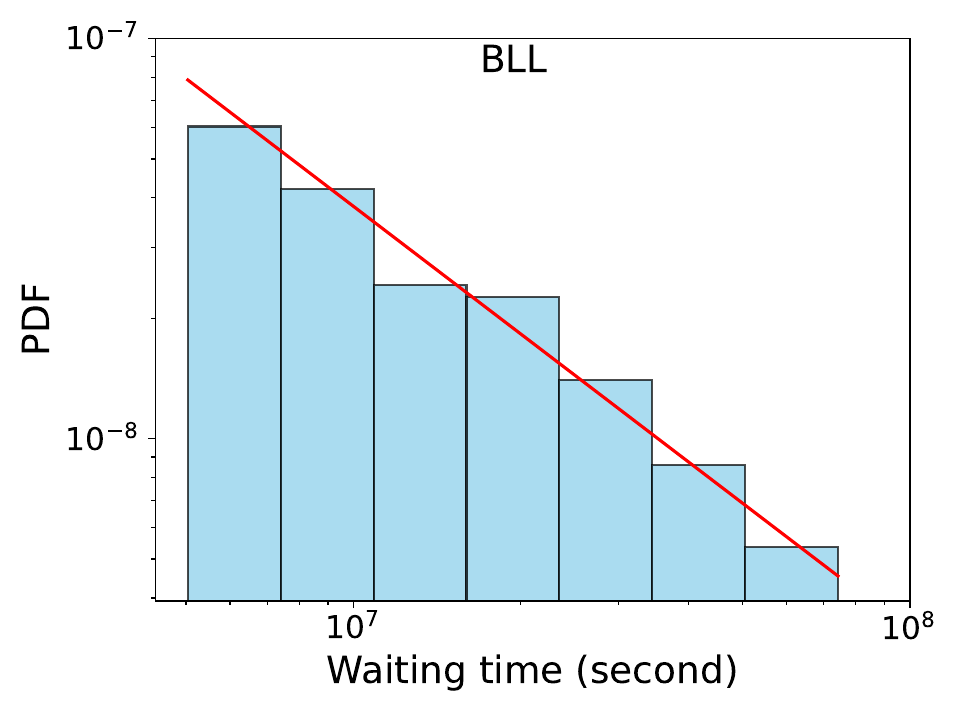}
    \end{subfigure}\hfill
    \begin{subfigure}[htbp]{0.33\textwidth}
        \centering
        \includegraphics[width=\textwidth]{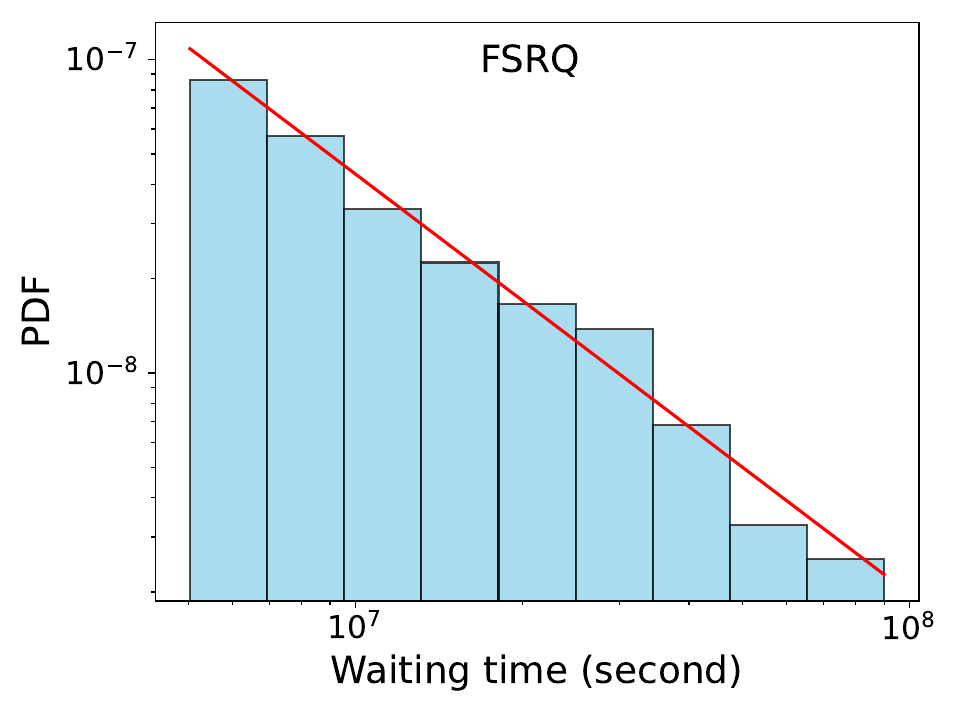}
    \end{subfigure}
    \caption{Waiting-time distribution of flares for all $\gamma$-ray blazars with known redshifts (\textit{left}), for those identified as or associated with BL Lacs (\textit{middle}), and for those identified as or associated with FSRQs (\textit{right}).}
    \label{fig:fig2}
\end{figure*}

\begin{figure*}[htbp]
    \begin{subfigure}[htbp]{0.33\textwidth}
        \centering
        \includegraphics[width=\textwidth]{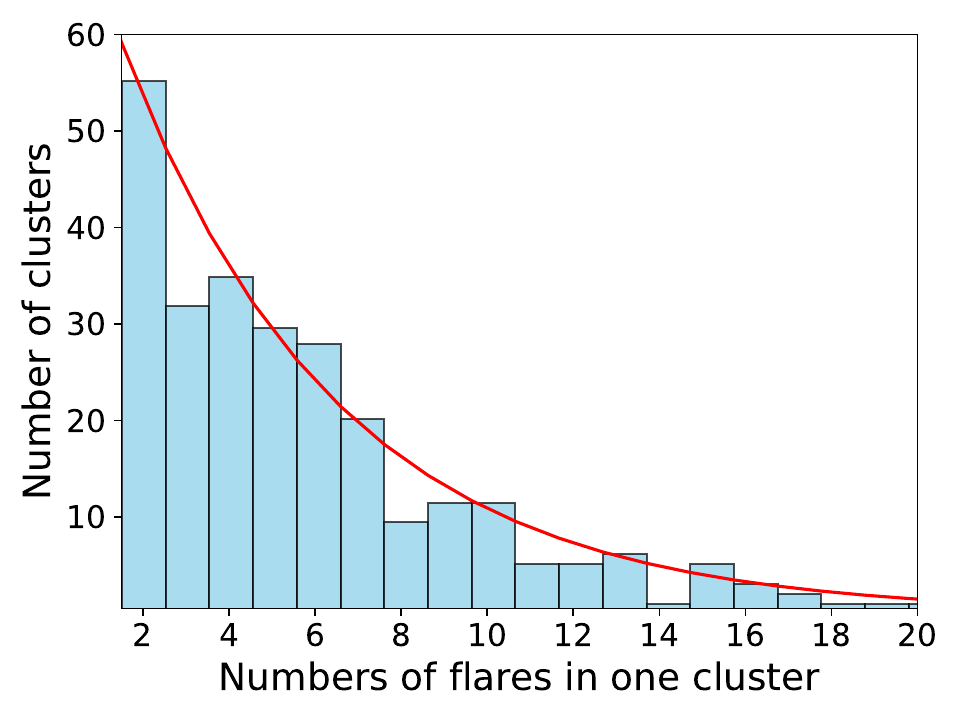}
    \end{subfigure}\hfill
    \begin{subfigure}[htbp]{0.33\textwidth}
        \centering
        \includegraphics[width=\textwidth]{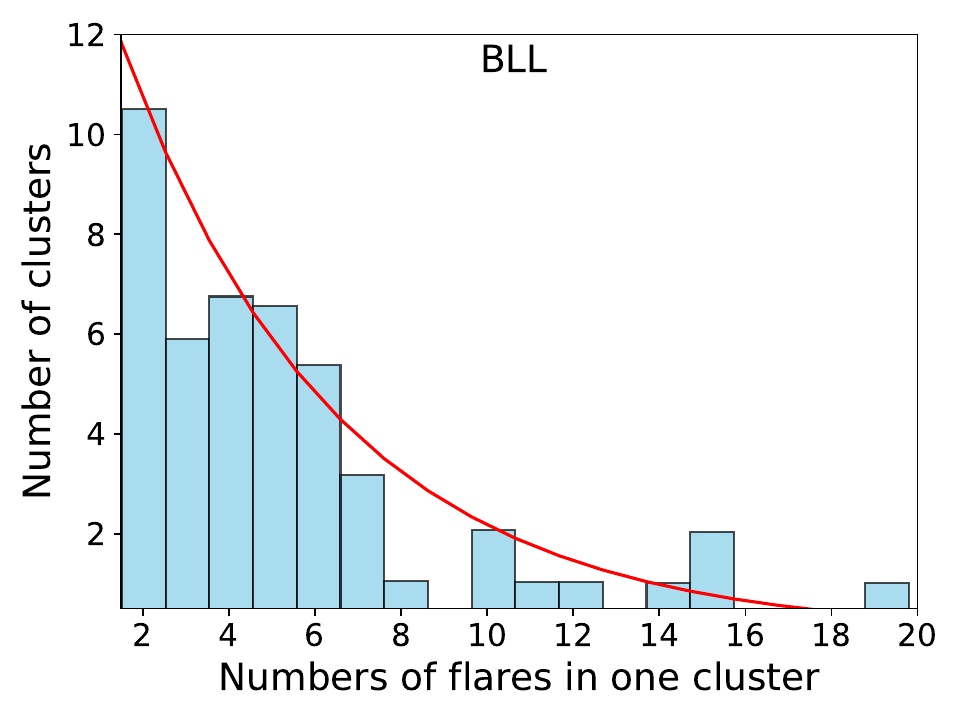}
    \end{subfigure}\hfill
    \begin{subfigure}[htbp]{0.33\textwidth}
        \centering
        \includegraphics[width=\textwidth]{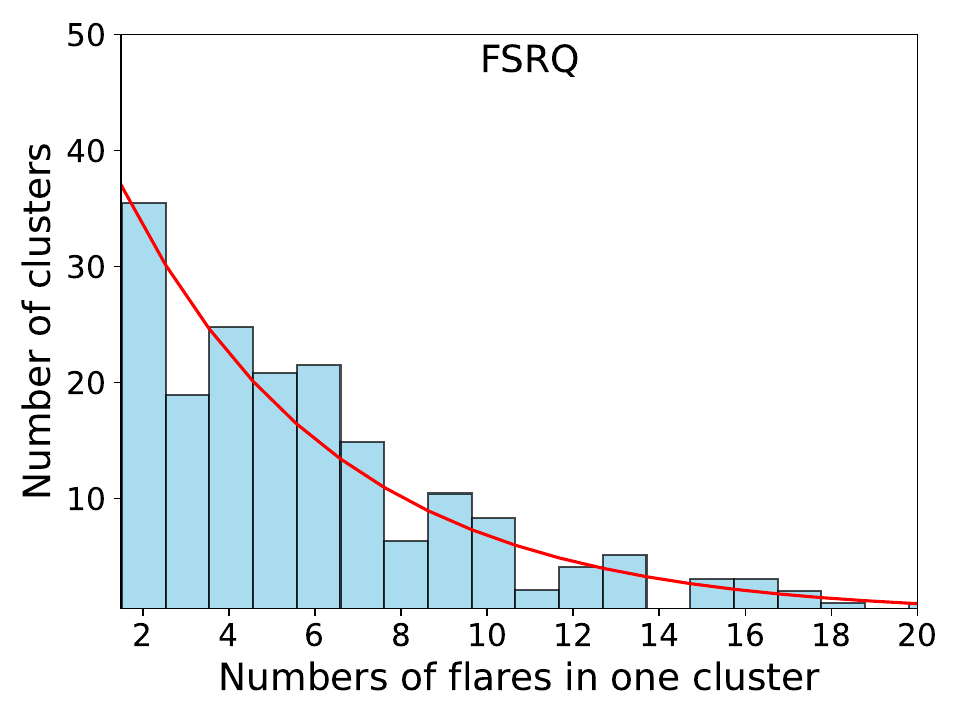}
    \end{subfigure}
    \caption{Distribution of flare clusters for $\gamma$-ray-emitting AGNs (\textit{left}), for those identified as or associated with BL Lacs (\textit{middle}), and for those identified as or associated with FSRQs (\textit{right}).}
    \label{fig:fig3}
\end{figure*}

\subsection{Extreme event definition}

Extreme events refer to occurrences that deviate significantly from the norm in a system.
A low probability makes these events difficult to predict using standard models.
These events often follow heavy-tailed distributions, such as power laws, where the likelihood of very large deviations does
not drop off quickly \citep[for a review, see][]{Sornette2004}.

Previous studies indicate that the $\gamma$-ray flux of a blazar exhibits a log-normal distribution over time
\citep[e.g.,][]{Kushwaha2017, Shah2018, Bhatta2020}.
Extreme events in the tail that exceed the log-normal behavior may indicate the coexistence of a wild-randomness process.
Such a process, operating at a smaller amplitude, may be discernible only in the tail beyond the main body of the log-normal distribution.
In this work, the analysis uses weekly binned $\gamma$-ray fluxes. The analysis fits a log-normal function to the flux distribution of each $\gamma$-ray source individually and uses the fitted parameters to estimate the number of events predicted above a given flux threshold, which it then compares with the observed number.

(xix) Number of extreme events: This parameter quantifies the number of extreme events in a given flare that are  
in excess of what a log-normal distribution predicts. The procedure is as follows: using the log-normal fit to the flux distribution of the source, the first step computes the probability that the largest observed flux could originate from the fitted log-normal function. If this probability is lower than the chance corresponding to a 4~$\sigma$ significance level, the procedure classifies the event as extreme. The procedure then proceeds iteratively. For the next largest event, the procedure computes the probability of observing this event and the first one. If this probability remains below the 4~$\sigma$ threshold, the procedure classifies both events as extreme. The process repeats for the three, four, and so on, largest events until the calculated probability exceeds the threshold. In short, this parameter measures how unusual a given flare is relative to the overall flux distribution of the $\gamma$-ray source.

\subsection{Definition of a flare cluster}
\label{sect:clustering}

The question of whether flares are isolated or occur in groups can help us to clarify how flares originate.  
Since higher-order flares occur within first-order flares, the distance between a first-order flare and
a simultaneously occurring higher-order flare is difficult to define. Therefore, this work uses only distances
between first order flares. The distance between two consecutive first-order flares equals the difference between the start time of the later flare and the stop time of the earlier flare. The durations of the flares are not relevant for calculating
this distance. 
For a sequence of many flares, the total distance equals the sum of distances between neighboring flares.

For each $\gamma$-ray source, this work computes the total time corresponding to intervals between flares. 
This equals the total time interval studied minus the combined duration of all first-order flares.
After determining this time span and the number of flares, $N$, the analysis uses 5,000 random realizations
to estimate the probability that a given combination of $k$ flares, where $2\leq k \leq N$, 
would occur by pure chance with a smaller total distance within k flares.
This employs random realizations drawn from a uniform distribution.
A combination is statistically significant if it occurs in fewer than 10\% of the realizations.     

(xx) Cluster minimum size: This parameter specifies the minimum size of a flare cluster, according to the criterion above, to which a given flare belongs.

(xxi) Cluster maximum size: This parameter specifies the maximum size of a flare cluster, according to the criterion above, to which a given flare belongs.
If a flare belongs to only one cluster, then the value of this parameter is identical to that of parameter (xx).

\subsection{Definition of the permutation entropy}

The permutation entropy measures the complexity of a time series by examining the order of values within segments \citep[][]{Bandt2002}.
Its computation partitions the one-dimensional series in overlapping column vectors, using hyperparameters: embedding dimension $D$ (vector length) and time delay $\tau$ (lag between elements).
The number of possible permutations grows factorially as $D!$, requiring much more data for reliable statistics at large $D$. 
With a total of 880 elements in the weekly flux time series and flare durations spanning far fewer elements, the analysis sets the embedding dimension to $D=2$ to avoid undersampling.
Partitioning the one-dimensional time series produces the D-dimensional vectors,
which map to unique permutations representing the ordinal rankings of their elements. Calculating the relative frequency $p$ of each permutation involves dividing
the number of times it occurs by the total number of vectors.
These frequencies then determine the permutation entropy of order $D$ of the time series, using
$PE_\mathrm{norm}=-\sum_{\mathrm{i}=0}^{D!} p_{\mathrm{i}} \log_{2} p_{\mathrm{i}}/\left(\log_{2} D!\right)$.
The $PE_\mathrm{norm}$ value ranges from 0 to 1, where a value near 0 signifies a regular, deterministic time series, and 
a value near 1 signifies a noisy, random one.

To increase the sensitivity of the permutation entropy for characterizing the flux distribution during a flare, the analysis identifies the turnover point, defined as the moment when the cumulative fluence reaches half of the total fluence 
of the flare. Starting from the turnover point, the analysis reflects all subsequent flux values relative to the last flux value $(F_{0})$ 
measured just before the turnover point. Specifically, each flux value $F_{\mathrm{A}}$ after the turnover point transforms according to $F_{\mathrm{A}} \Rightarrow 2\times~F_{0} - F_{\mathrm{A}}$. This procedure enabled us to estimate the
permutation entropy for flares better. The rationale is that rising and falling segments of the flux series 
typically correspond to two distinct ordinal patterns, whereas the reflection procedure yields a preferential
correspondence to a single rising ordinal pattern.

(xxii) Permutation entropy: This parameter reports the permutation entropy for embedding dimension $D=2$ and time delay 
$\tau=1$, after reflecting the flare.

The standard computation of permutation entropy does not take flux uncertainties into account. However, in the presence
of such uncertainties, the ordinal pattern should be considered probabilistic in nature. In other words, for any two
flux values with associated uncertainties, each of the two possible ordinal patterns has a certain probability, 
depending on the magnitude of uncertainties.
To compute the probability of belonging to each of the two ordinal patterns, this analysis uses simulations that assume each flux value follows a Gaussian function. 
These simulations determine, for every set of two flux values (with uncertainties), the frequency with which
each of the two ordinal patterns occurs. In this generalized method, the number of occurrences for a pattern can be a fractional
number, in contrast with the whole numbers used in the traditional method. Hereafter, the generalized permutation entropy denotes the permutation entropy computed using this generalized method. 

(xxiii) Generalized permutation entropy: This parameter reports the generalized permutation entropy for embedding 
dimension $D=2$ and time delay $\tau=1$, after reflecting the flare.

\section{Results}

This section presents and interprets the distributions of parameters introduced above.

\subsection{Duration}
\label{dur}

Figure \ref{fig:fig1} shows the normalized distribution of flare durations. It includes the flares of all orders except low-quality first-order flares (with quality below 0.5).
The left panel of Fig. \ref{fig:fig1} shows the distribution of flare durations in the sources with known redshifts, corrected for redshift. The middle and right panels show the duration redshift-corrected distributions of subclasses BLL Lac and FSRQ sources.
The selected time range shown in Fig. \ref{fig:fig1} avoids the shortest and longest flares, in which
the boundary effects can influence the number of observed occurrences. The selection of the lower bound corresponding to flares
with duration of three weeks allows us to mitigate (a) the difficulty of detecting numerous short flares with low fluences  
and (b) the pile-up effect that causes all flares with duration of less then one
week appear as those with a duration of one or two weeks, depending on the location of a flare with respect to the weekly bins.
The distributions show that the number of flares with
long durations is significantly smaller than that with short durations. The number of flares with durations longer than
five years is only twelve in the entire sample. 
These longest flares are difficult to detect, given that their duration is comparable with
the total time interval considered in this work. The average duration of flares in the entire sample within the selected bounds is thirteen weeks.
The dynamical range for the observed distribution of duration spans about one and a half magnitudes.
 
\begin{figure*}[htbp]
    \begin{subfigure}[htbp]{0.33\textwidth}
        \centering
        \includegraphics[width=\textwidth]{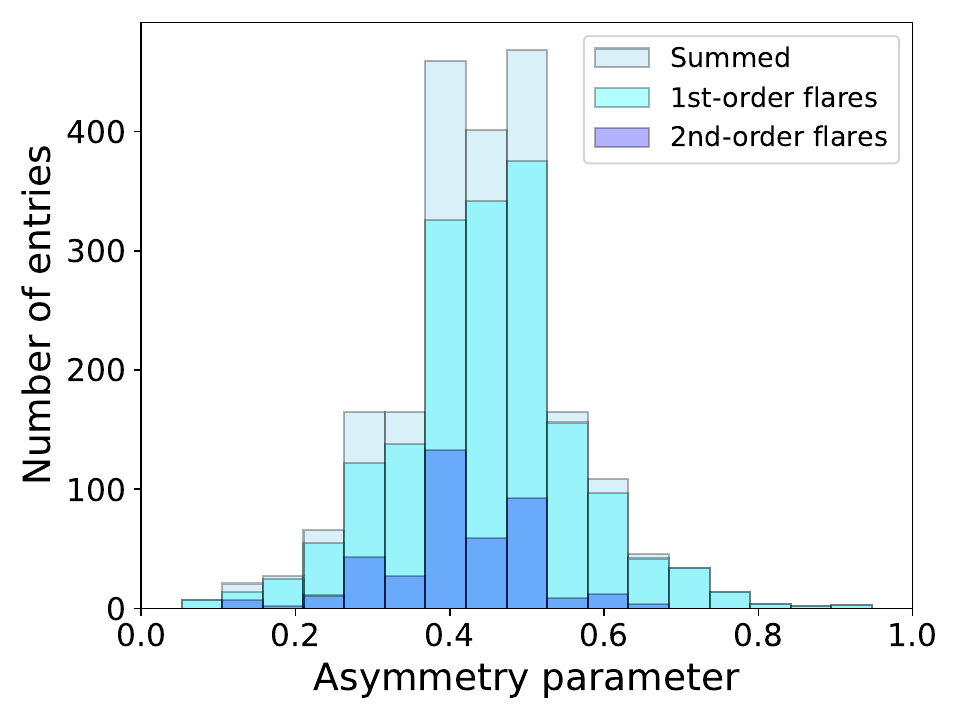}
    \end{subfigure}\hfill
    \begin{subfigure}[htbp]{0.33\textwidth}
        \centering
        \includegraphics[width=\textwidth]{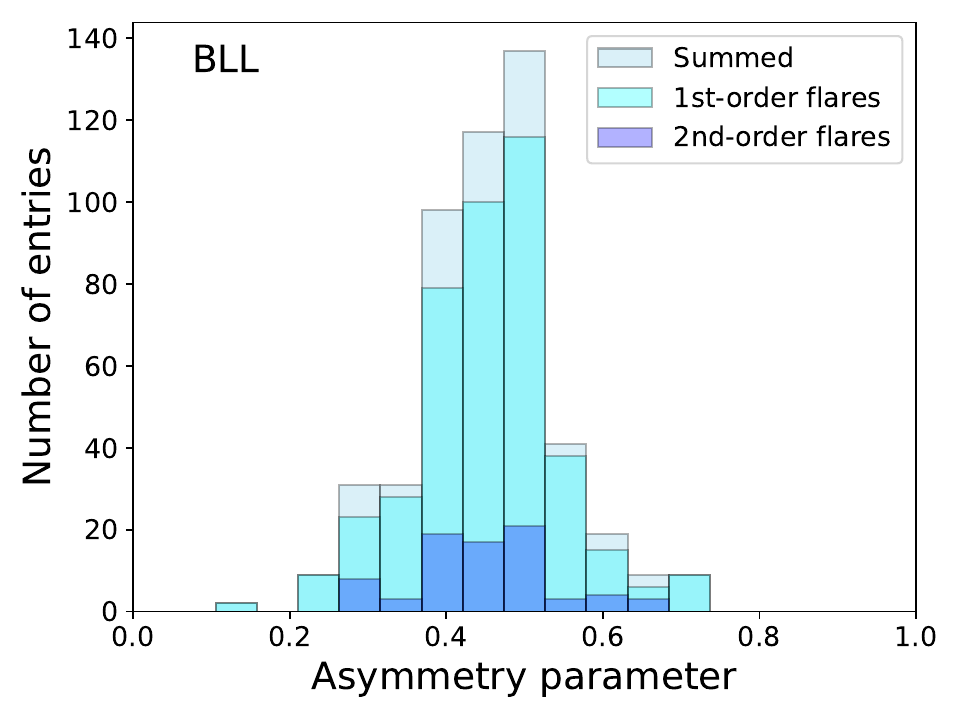}
    \end{subfigure}\hfill
    \begin{subfigure}[htbp]{0.33\textwidth}
        \centering
        \includegraphics[width=\textwidth]{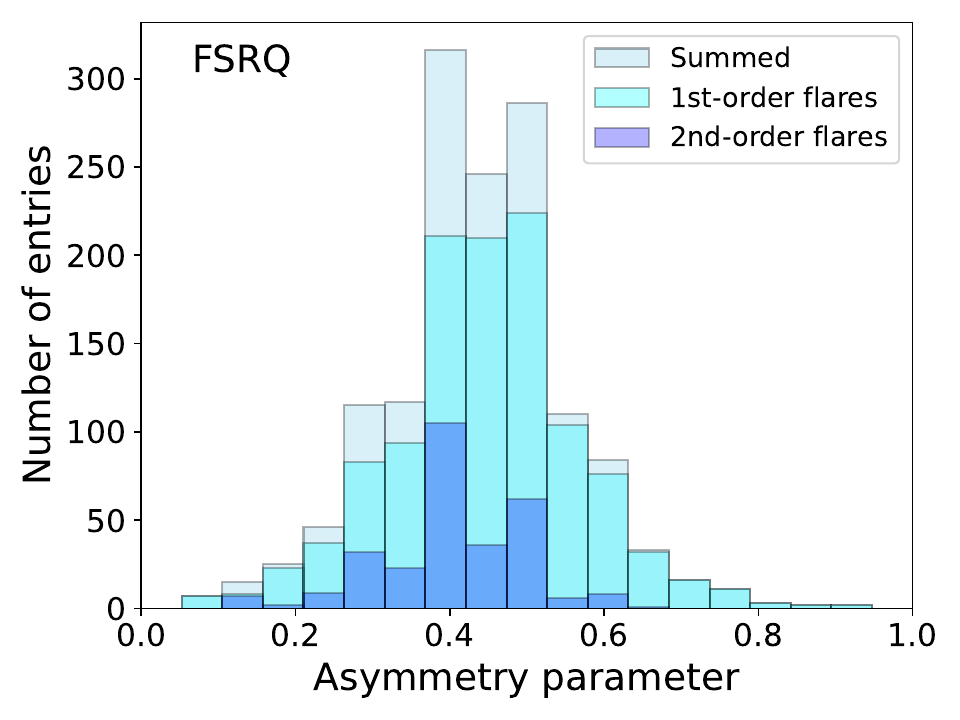}
    \end{subfigure}
    \caption{Asymmetry parameter distribution for $\gamma$-ray-emitting AGNs (\textit{left}), for those identified as or associated with BL Lacs (\textit{middle}), and for those identified as or associated with FSRQs (\textit{right}).}
    \label{fig:fig4}
\end{figure*}

In addition to the observed trend of decreasing with duration, the power-law function provides a sensible fit
to this distribution for all the flares and those seen in blazar subclasses. The power-law indices for the BL Lac sample and
the FSRQ sample are $\alpha_{\mathrm{BLL}}=1.75\pm0.04_{\mathrm{stat}}\pm0.25_{\mathrm{sys}}$, and 
$\alpha_{\mathrm{FSRQ}}=2.04\pm0.03_{\mathrm{stat}}\pm0.16_{\mathrm{sys}}$, respectively. These estimates of systematic
uncertainties employ the time intervals with doubled and halved sizes.
The power-law index for the entire sample is $\alpha=1.95\pm0.03_{\mathrm{stat}}\pm0.17_{\mathrm{sys}}$.
The duration distribution for BL Lac sources is systematically harder than that for FSRQ sources by 0.28-0.42 across the three tested interval sizes. 
Given that more structured flares, which 
contain subflares of higher orders, may lead a softer distribution of flare duration, 
we repeated the analysis for first-order flares of FSRQ sources. The power-law index for these FSRQ first-order flares 
is $1.96\pm0.03_{\mathrm{stat}}\pm0.17_{\mathrm{sys}}$. Therefore, the more structured flares cannot fully explain the difference between
the duration distributions of flares recorded in BL Lac and FSRQ sources. 
The case with a power law of $\alpha=2$, where the variance is infinite, corresponds to a wild
randomness, indicating the duration of a flare drawn for this distribution can be very large and extreme events dominate
the dispersion. The present analysis is suggestive of a heavy-tailed character, but flare durations of about one and a half magnitudes limit the studied range. The case of $\alpha=2$ is a boundary above which reliable forecasts about averages are still possible 
and below which a typical behavior does not exist. 
This pattern is similarly observed in forest fire sizes following scale-invariant statistics 
described by  a power-law distribution with exponent $\alpha\approx2$, word frequency distributions, 
city population sizes, and network traffic patterns. This universal scaling behavior signifies that in these systems, the largest individual realizations (e.g., fires or words) consistently account for a substantial portion of the total phenomenon, 
reflecting an inherent organization rather than anomalous outliers \citep[for a review, see][]{Markovic2014}.

\subsection{Waiting time}
\label{wt}

Figure \ref{fig:fig2} shows the normalized distribution of flare waiting times. It includes the flares of first order, which 
represent major events compared to subflares.
The left panel of Fig. \ref{fig:fig2} shows the redshift-corrected distribution of flare waiting times for the sources with known redshifts, while the middle and right panels show the corresponding distributions for BL Lac and FSRQ sources.
Given the expectation that the waiting time between two flares is typically longer than the flares themselves 
(otherwise, the states with a different flux from the quiescent states would be called as depressions instead of flares),
the lower bound on the waiting time used in this work corresponds to eight weeks.
The average waiting time for flares
in the entire sample within the selected bounds is thirty eight weeks.

The distribution of waiting times shown in Fig. \ref{fig:fig2} decreases monotonically.
The power-law function provides 
a sensible fit to this distribution for all the flares and those seen in the two blazar subclasses. The power-law indices are 
$\beta=1.24\pm0.05_{\mathrm{stat}}\pm0.22_{\mathrm{sys}}$, $\beta_{\mathrm{BLL}}=1.06\pm0.16_{\mathrm{stat}}\pm0.26_{\mathrm{sys}}$, and $\beta_{\mathrm{FSRQ}}=1.34\pm0.05_{\mathrm{stat}}\pm0.32_{\mathrm{sys}}$ for the entire sample of flares,
the sample of flares in BL Lac sources, and the sample of flares in FSRQ sources, respectively. Similarly to the duration
distribution, the waiting time distribution for BL Lac sources is harder than that of FSRQ sources. This shows that the
longer flares and longer waiting times are more often occurring for BL Lac sources than FSRQ sources.
The power-law indices for waiting-time distribution are harder than those for duration distribution.
Moreover, the power-law
indices for waiting times are strictly less than 2, suggesting that the chance that the waiting time can be very long is large and
even the average value is infinite under the power-law model.
This fact makes predictions of when a new flare will happen unreliable due to underlying wild randomness. 

\subsection{Doppler-corrected temporal characteristics}

Using a sample of 350 blazars (275 FSRQs and 75 BL Lacs) with Doppler factors estimated via jet radiative power and broad-line region luminosity \citep[][]{Zhang2020}, accounting for 60\% for all cataloged flares (70\% for FSRQs, and 48\% for BL Lacs), enables the assessment of flare duration and waiting-time distributions. Without Doppler corrections, the power-law index for the duration distribution is $1.9\pm0.1$ (sample), $1.9\pm0.1$ (FSRQs), and $1.7\pm0.1$ (BL Lacs), and the power-law index for the waiting-time distribution is $1.5\pm0.1$ (sample), $1.5\pm0.1$ (FSRQs), and $1.4\pm0.1$ (BL Lacs). These values are consistent with those reported in Sects. \ref{dur} and \ref{wt}.

Multiplying a flare's temporal characteristics by the corresponding blazar Doppler factor yields the corrected temporal characteristics. The intervals used for fitting correspond to those used above multiplied by the mean Doppler factor for each sample. When accounting for Doppler factors, the power-law index for the duration distribution is $1.7\pm0.1_{\mathrm{stat}}$ (sample), $1.8\pm0.1_{\mathrm{stat}}$ (FSRQs), and $1.5\pm0.1_{\mathrm{stat}}$ (BL Lacs); the power-law index for the waiting-time distribution is $1.3\pm0.1_{\mathrm{stat}}$ (sample), $1.4\pm0.1_{\mathrm{stat}}$ (FSRQs), and $1.3\pm0.1_{\mathrm{stat}}$ (BL Lacs). The systematic uncertainties of $\approx0.2$, determined as above, remain dominant.
The power-law indices for temporal characteristics computed with and without taking the Doppler factor into account are comparable, which
supports the hard power-law indices. However, it is noteworthy that using eight-year gamma-ray flux averages for blazar Doppler factors \citep[see][]{Zhang2020} may not accurately capture rapid conditions during individual flares.

\subsection{Flare clusters}

Figure \ref{fig:fig3} shows the number of detected clusters versus the number of flares within each cluster.
The panels of Fig. \ref{fig:fig3} show the distributions of clusters for the entire sample of sources and for
the samples of BL Lac and FSRQ sources. Each of these distributions are decreasing functions and, thus, the
clusters containing a few flares are the most frequently observed. The clusters included in this figure are
the largest possible clusters that satisfy the threshold level (see Sect. \ref{sect:clustering}). For each 
of these distributions, the number of clusters with two flares appears to be about twice the number of clusters with three flares.
The excess is of 2.5 $\sigma$ statistical significance for the entire sample of sources.
The number of clusters with more than 20 flares is quite small. The number of flare clusters
in FSRQ sources, that is 187, is significantly higher than that in BL Lac sources, that is 50.
The number of first-order flares in FSRQ sources and BL Lac sources (including those not observed in clusters)
with durations longer than 2 weeks is 945 and 344, respectively.
This suggests that FSRQ sources exhibit higher numbers of flares and flare clusters per source than BL Lac sources.

The exponential functions provide sensible fits to the distributions of flare clusters for the entire source
sample and the blazar subclasses. The characteristic scale for each of these exponential functions is approximately five flares. These exponential distributions can be understood by considering the following mathematical
model. This model introduces a threshold waiting time. A new cluster of flares begins whenever the waiting time 
is greater than this threshold value. All flares that occur after that, where the waiting time between them is less than
or equal to the threshold value belong to the same cluster. The number of flares in a cluster is essentially the number
of times when a waiting time is drawn from the short-time part of the power-law distribution of waiting times before finally
a waiting time that exceeds the threshold value is drawn. The process of grouping flares separated by short waiting times (below 
the threshold value) and ending a cluster when a long waiting time (above the threshold value) occurs
corresponds to a Bernoulli stopping-process splitting of a power-law signal.
While the exact distribution of cluster sizes in this case is geometric (discrete),
its tail behavior is exponential.

\subsection{Asymmetry parameter}

Figure \ref{fig:fig4} shows the distribution of the asymmetry parameter for the entire sample of sources and the BL Lac and
FSRQ samples. It also shows the distributions for the first-order flares and for the second-order flares separately.
Visual inspection of these distributions suggests that they are broadly consistent with symmetry with respect to
the central times of the flares. The mean values and the standard deviations of the turnover position for the entire sample,
the sample of BL Lac sources, and the sample of FSRQ sources are $0.44$ ($\sigma=0.11$), $0.45$ ($\sigma=0.09$), and $0.44$ ($\sigma=0.12$), respectively.
For first-order flares only, the corresponding mean values and standard deviations of the turnover position 
are $0.45$ ($\sigma=0.12$), $0.45$ ($\sigma=0.09$), and $0.45$ ($\sigma=0.12$), respectively.
For second-order flares only, the mean values and standard deviations of the turnover position for the entire sample,
the sample of BL Lac sources, and the sample of FSRQ sources are $0.41$ ($\sigma=0.09$), $0.45$ ($\sigma=0.08$), and $0.40$ ($\sigma=0.09$), respectively.

The turnover positions for flares of different blazar subclasses and orders are broadly compatible, suggesting that similar mechanisms shape their temporal profiles. Their mean values are below 0.5 but close to it, indicating a mild tendency for turnover to occur earlier than the nominal midpoint. However, the dispersions are larger than the offsets from 0.5, suggesting consistency with overall near-symmetric behavior, with a substantial number of flares on both sides of the midpoint.  Such near-symmetry can be explained by flare profiles being shaped by light-travel-time effects in compact emitting regions (e.g., blobs in relativistic jets).
In such a regime, the finite speed of light and the spatial extent of the emitting region (typically on the order of $10^{15}$-$10^{16}$ cm) cause photons emitted from different parts of the region to arrive at the observer with different delays. For a roughly homogeneous region, the superposition of these delayed contributions produces an approximately symmetric envelope for the flare profile (e.g., Finke, 2024). If particle acceleration or radiative cooling processes dominate the flare shape, strongly offset turnover positions are possible; however, such cases are not dominant in the observed distribution.

\subsection{Cap-to-stem ratio}

\begin{figure}[htbp]
    \centering
    \includegraphics[width=0.42\textwidth]{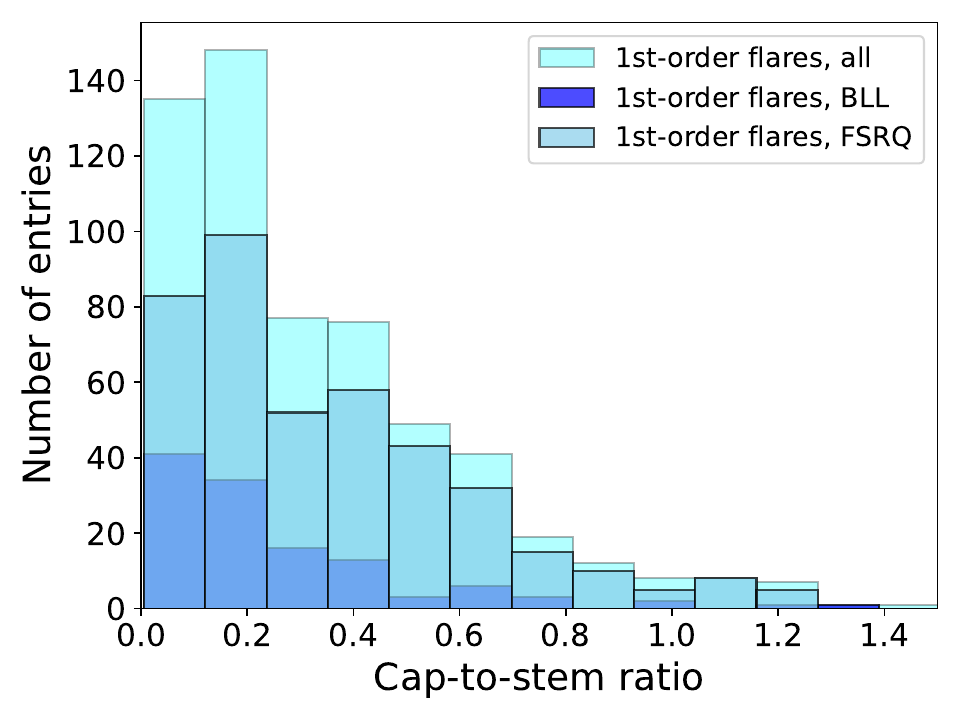}
    \caption{Cap-to-stem ratio distribution for first-order flares in all $\gamma$-ray-emitting AGNs, including those identified as or associated with BL Lac or FSRQ sources.}
    \label{fig:fig5}
\end{figure}

The cap-to-stem ratio reflects the degree of flare structure, with higher ratios associated with more structured flares.
Figure \ref{fig:fig5} shows the distributions of the cap-to-stem ratio for flares belonging to the entire sample of
sources, as well as to the samples of FSRQ and BL Lac sources. 
In most cases, the recorded fluences
are higher in the stem than in the cap of flares.
The average cap-to-stem ratio for the entire source sample is 0.34.

The cap-to-stem ratio provides an important diagnostic for blazar subclasses, capturing the trend that FSRQs appear to show more structured flares than BL Lac objects.
Each of the distributions in Fig. \ref{fig:fig5} has a peak at low values of the cap-to-stem
ratio. 
In the first ten bins, the numbers of entries for FSRQ sources [83, 99, 52, 58, 43, 32, 15, 10,  5,  8] exceed those
for BL Lac sources
[41, 34, 16, 13, 3, 6, 3, 0, 2, 0]. In the first four bins, where the numbers of entries corresponding to BL Lac sources
are greater than 10, the ratios of the numbers for FSRQ sources to that for BL Lac sources are 2.0, 2.9, 3.2, and 4.5 and, therefore,
form an increasing sequence. This shows that FSRQ sources typically have higher cap-to-stem ratios than BL Lac sources.
The average cap-to-stem ratio for FSRQ and BL Lac sources are 0.37 and 0.26, respectively.
In the subsamples of first-order flares containing at least one
second-order flare for FSRQ and BL Lac sources, the average numbers of second-order flares per one first-order flare is 
1.95 and 1.17, respectively. The higher relative number of second-order flares for FSRQ sources aligns with the obtained tendency
of their higher average cap-to-stem ratio.

\subsection{Fluence}

\begin{figure}[htbp]
    \centering
    \begin{subfigure}[htbp]{0.42\textwidth}
        \centering
        \includegraphics[width=\textwidth]{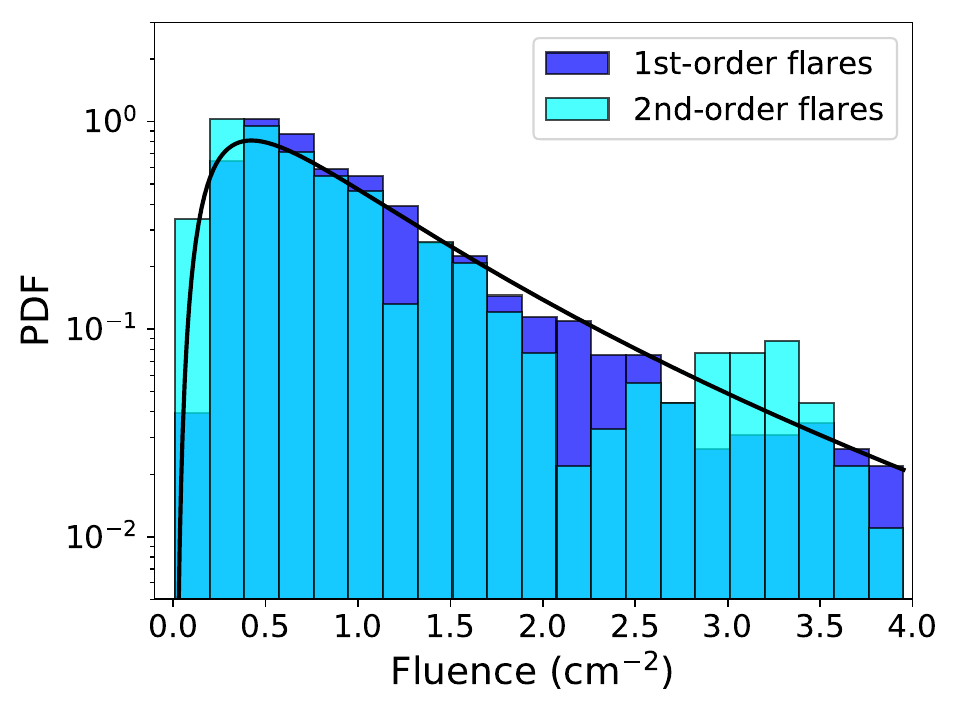}
    \end{subfigure}\hfill
    \caption{Fluence distribution for first-order and second-order short flares in all $\gamma$-ray-emitting AGNs.}
    \label{fig:fig6}
\end{figure}

Figure \ref{fig:fig6} shows the fluence distributions of short flares for the entire source sample, providing the best statistics.
Selecting flares with durations between three weeks and one-third of a year enables a direct comparison across first- and second-order flares and partially mitigates the bias of second-order flares toward shorter durations
relative to first-order flares. Since second-order flares occur during longer first-order flares,
Fig. \ref{fig:fig6} examines whether these second-order flares are similar to or different from short first-order flares. 
The comparison shows that the distributions are broadly consistent with one another, suggesting that the two flare types may share a common origin.
Alongside comparing their similarity, an additional question concerns the shape of the distributions. Figure \ref{fig:fig6} shows a log-normal fit to the joint distribution. 
The peak of second-order flares occurs at a lower fluence value, likely due to the previously noted bias; otherwise, the fit provides a reasonable description.

\begin{figure}[htbp]
        \centering
        \includegraphics[width=0.42\textwidth]{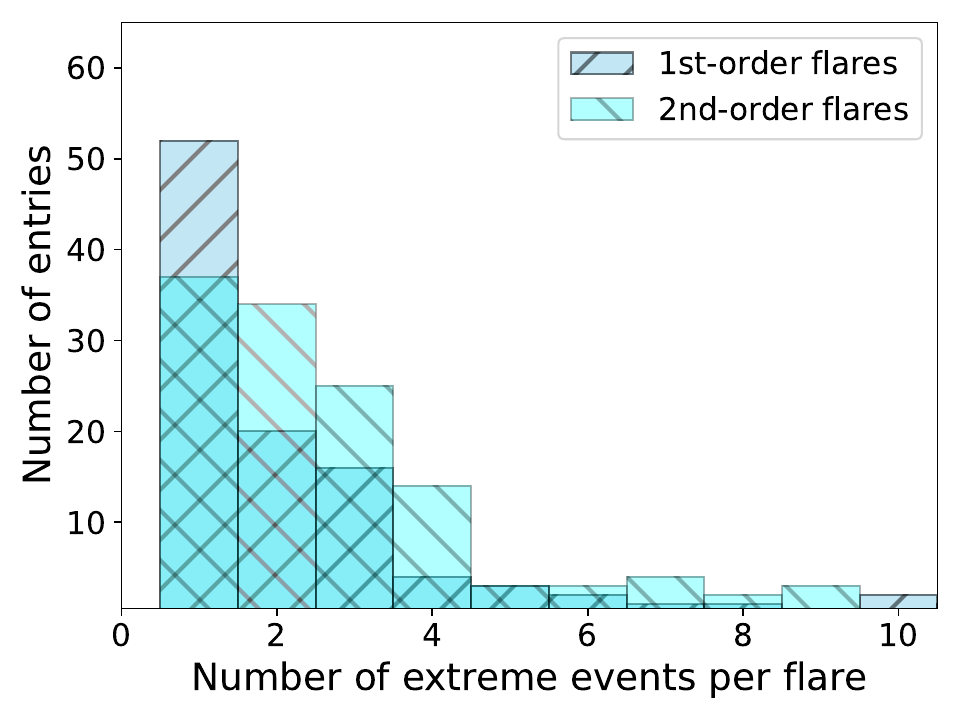}
    \caption{Distribution of extreme events for first-order and second-order flares in all $\gamma$-ray-emitting AGNs.}
    \label{fig:fig7}
\end{figure}

The log-normal distribution naturally arises from multiplicative processes, in which a quantity is repeatedly multiplied by 
independent random factors. 
Observations indicate that the flux distributions for individual blazars often follow log-normal distributions 
\citep[e.g.,][]{Kushwaha2017, Shah2018}. 
Flux in a given time bin typically reflects the combined contribution of multiple processes and cannot be attributed to a single physical system.
In contrast, individual flares represent distinct physical systems, and the ensemble of these flares, shown in Fig. \ref{fig:fig6}, may
follow a log-normal distribution.
This pattern may suggest that multiplicative processes operate within individual flares. Alternatively, the log-normal peak may arise not from an intrinsic property of the flare distribution, but from the suppression of low-fluence flares caused by the instrument's sensitivity.

\subsection{Extreme events}

Log-normal distributions describe the core of the flux distributions, while extreme events lie outside this main range.
These extreme events with corresponding high fluxes are naturally more likely to be observed during flares.
Figure \ref{fig:fig7} shows the number of extreme events that occurred during flares,
considering first- and second-order flares separately.
Second-order flares exhibit higher fluxes than their parent first-order flares;
therefore, the probability of observing extreme, high-flux events during second-order flares is higher.
The distributions shown in Fig. \ref{fig:fig7} reveal that the number of flares with
two, three, and four events is higher for second-order flares.

The blazar sample contains sources hosting flares with five or more extreme events. The two FSRQ sources PKS 0402-362 and 4C +28.07 exhibit third-order flares with five and seven extreme events, respectively. Eleven sources exhibit second-order flares with five or more extreme events. Four of these eleven sources exhibit at least two such flares, namely FSRQ sources PKS 0250-225, PKS 1441+25, 4C +38.41, and PKS 1830-211. Four sources exhibit at least two first-order flares with five or more extreme events. These four sources include two FSRQs PKS 0346-27 and 4C +38.41 and two BL Lac sources PKS 0735+17 and S5 2007+77. This suggests that extreme events are ubiquitous in blazars. The two sources with the largest number of extreme events during flares are FSRQs PKS 0346-27 and 4C +38.41 with 103 and 109 extreme events, respectively. These two sources significantly  contribute to the total number of extreme events (588) detected in FSRQs and are comparable in numbers to the total in BL Lacs (136), thereby warranting a dedicated study.

\subsection{Permutation entropy}

\begin{figure*}[htbp]
    \begin{subfigure}[htbp]{0.33\textwidth}
        \centering
        \includegraphics[width=\textwidth]{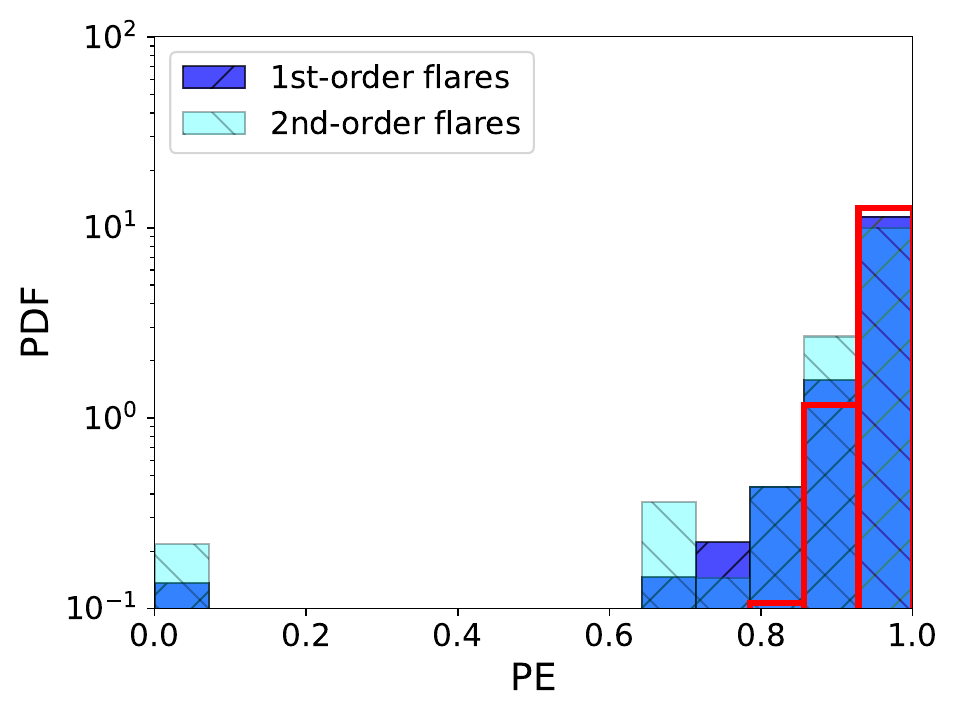}
    \end{subfigure}\hfill
    \begin{subfigure}[htbp]{0.33\textwidth}
        \centering
        \includegraphics[width=\textwidth]{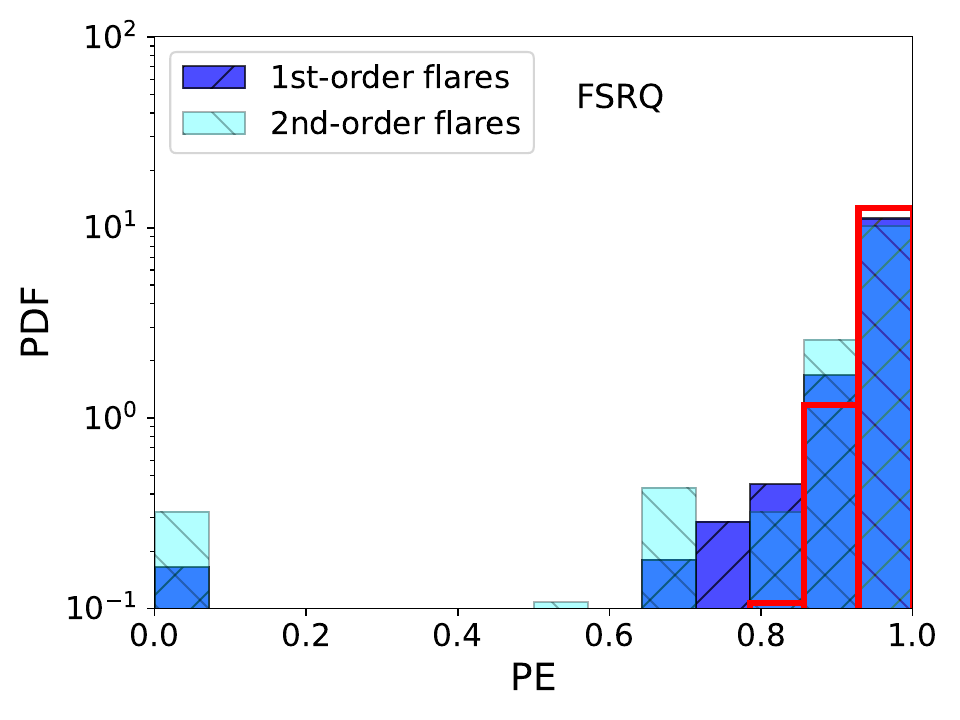}
    \end{subfigure}\hfill
    \begin{subfigure}[htbp]{0.33\textwidth}
        \centering
        \includegraphics[width=\textwidth]{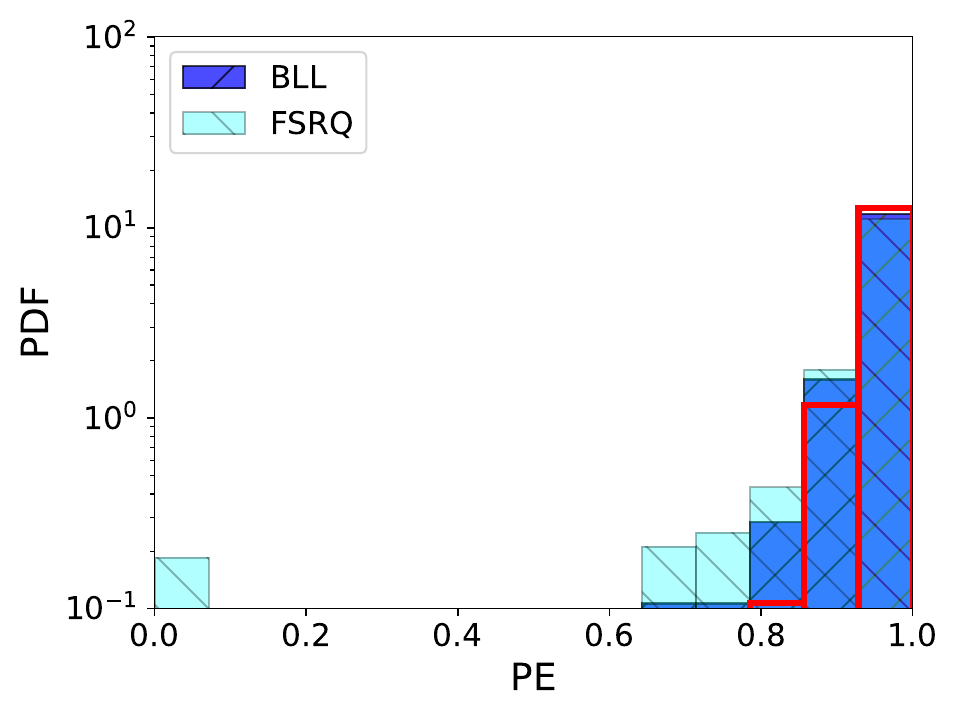}
    \end{subfigure}
    \begin{subfigure}[htbp]{0.33\textwidth}
        \centering
        \includegraphics[width=\textwidth]{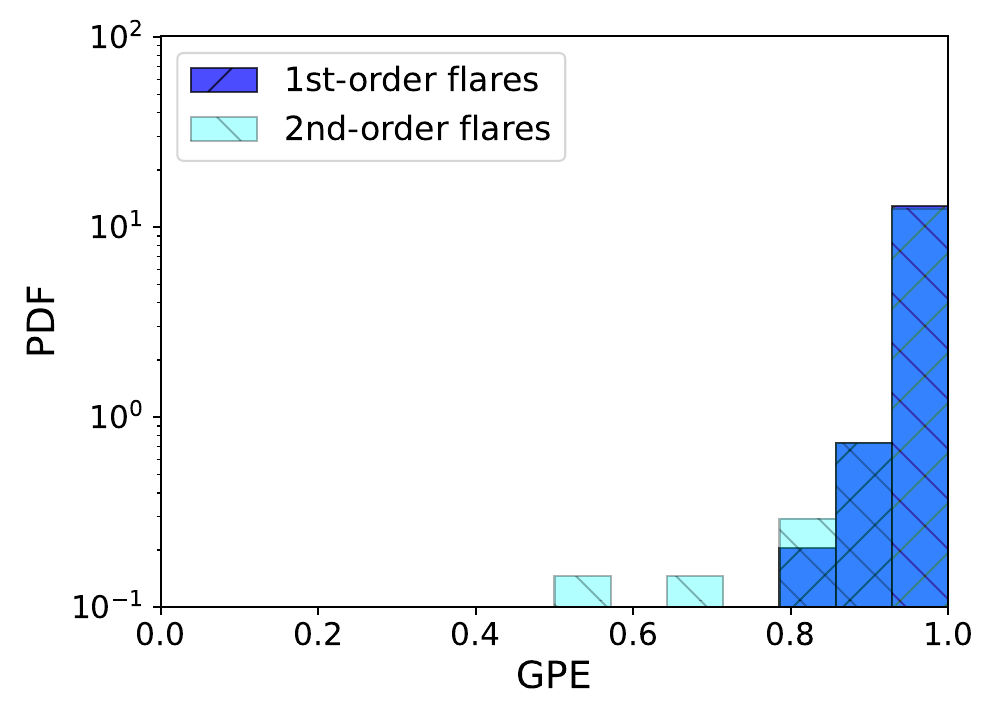}
    \end{subfigure}\hfill
    \begin{subfigure}[htbp]{0.33\textwidth}
        \centering
        \includegraphics[width=\textwidth]{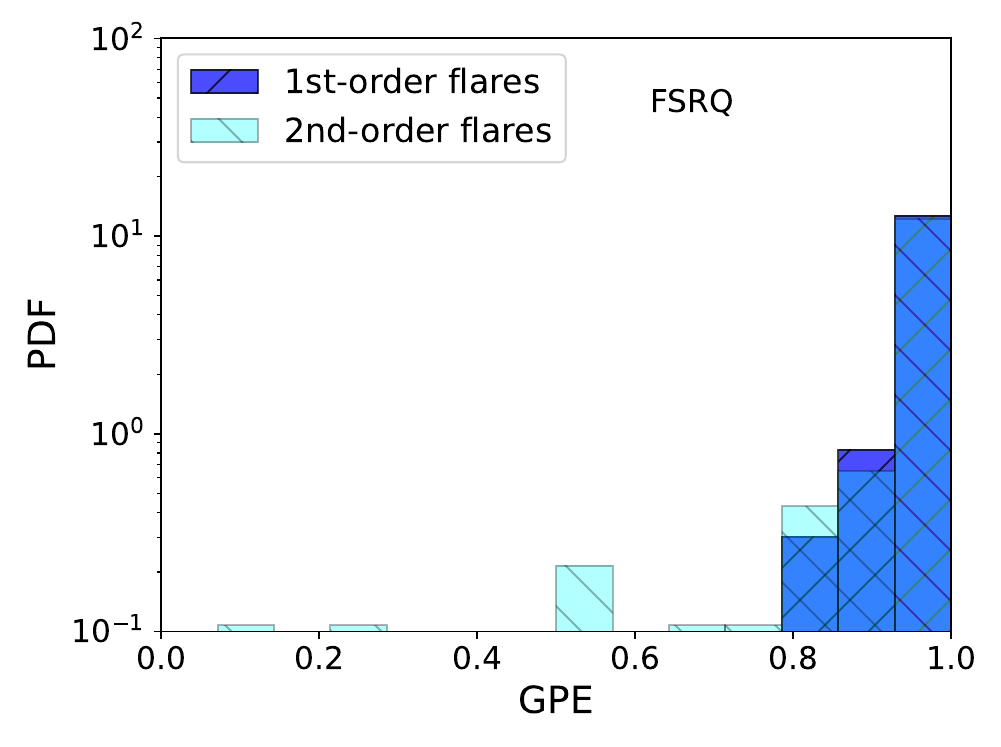}
    \end{subfigure}\hfill
    \begin{subfigure}[htbp]{0.33\textwidth}
        \centering
        \includegraphics[width=\textwidth]{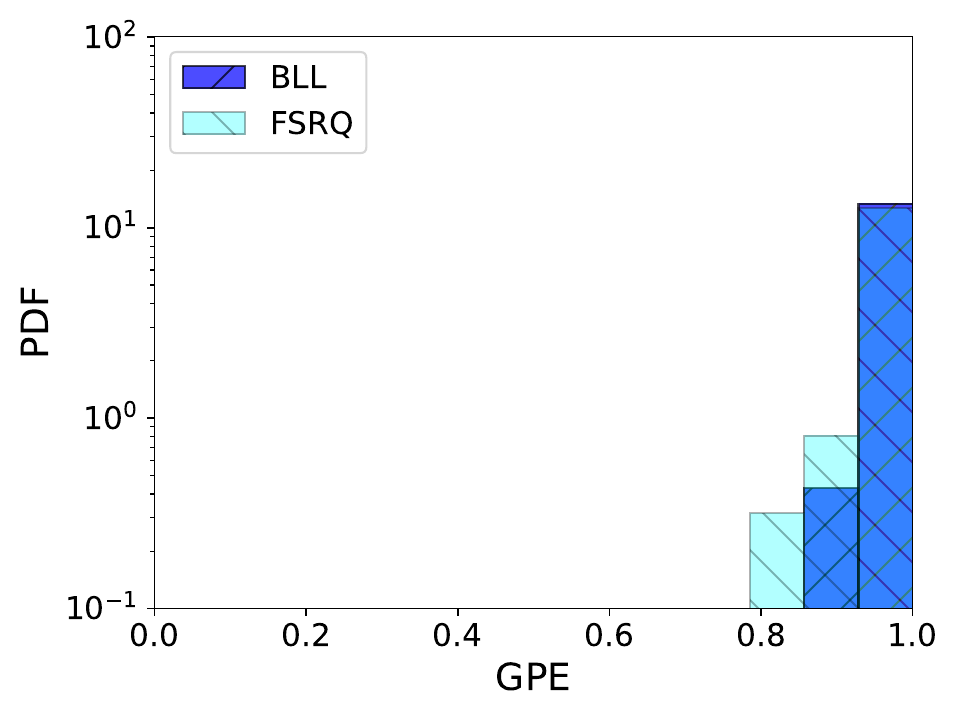}
    \end{subfigure}
    \caption{Distributions of permutation entropy (\textit{top row}) and generalized permutation entropy (\textit{bottom row}) are shown individually for first-order and second-order flares in all $\gamma$-ray-emitting AGNs (\textit{left panels}) and for FSRQs (\textit{middle panels}). The right panels show these distributions separately for BL Lac and FSRQ sources.}
    \label{fig:fig8}
\end{figure*}

The quantification of a permutation-entropy distribution relies on simulations. 
By accounting for the durations of all flares (corresponding to the numbers of weekly bins), the simulations generate uniformly distributed data points, yielding a synthetic distribution.
Figure \ref{fig:fig8} shows this synthetic distribution, with thickly outlined bars in the three upper panels. 
The maximum of the synthetic distribution occurs in the bin with the highest values, as expected for uniformly random data points.
The next bin is less populated but still contains a non-negligible fraction of realizations. 
These realizations exhibit some apparent orderliness purely by chance. 
The left and middle upper panels of Fig. \ref{fig:fig8} also show the observed
distributions of permutation entropy for first-order and second-order flares for the entire source sample and
the FSRQ source sample, respectively. The right upper panel shows the observed
distributions of permutation entropy for first-order and second-order flares jointly, for the FSRQ and BL Lac sources.
The bin with the highest permutation-entropy values is also the most populated in the observed distribution, and
the next bin is the second most populated. This trend suggests the lack of a short-term memory during each flare.
With the embedding dimension set to 2, the permutation analysis probes short-term memory. The following three bins
contain a non-negligible fraction of counts, suggesting that the observed data may display greater orderliness than
the simulated random data.

The lower panels of Fig. \ref{fig:fig8} are for the generalized permutation entropy for the same cases as reported in the
upper panels, taking flux uncertainties into account. These results confirm that (1) the maximum corresponds to the bin with the highest value and that
(2) the next bin is the second most populated, indicating robustness against flux uncertainties.
The difference seen between the upper and lower panels is the presence of occurrences in the lowest bins in the former.
This difference likely arises from short flares with large flux uncertainties contributing to the lowest bin of the permutation-entropy distribution.

\begin{figure*}[htbp]
    \begin{subfigure}[htbp]{0.33\textwidth}
        \centering
        \includegraphics[width=\textwidth]{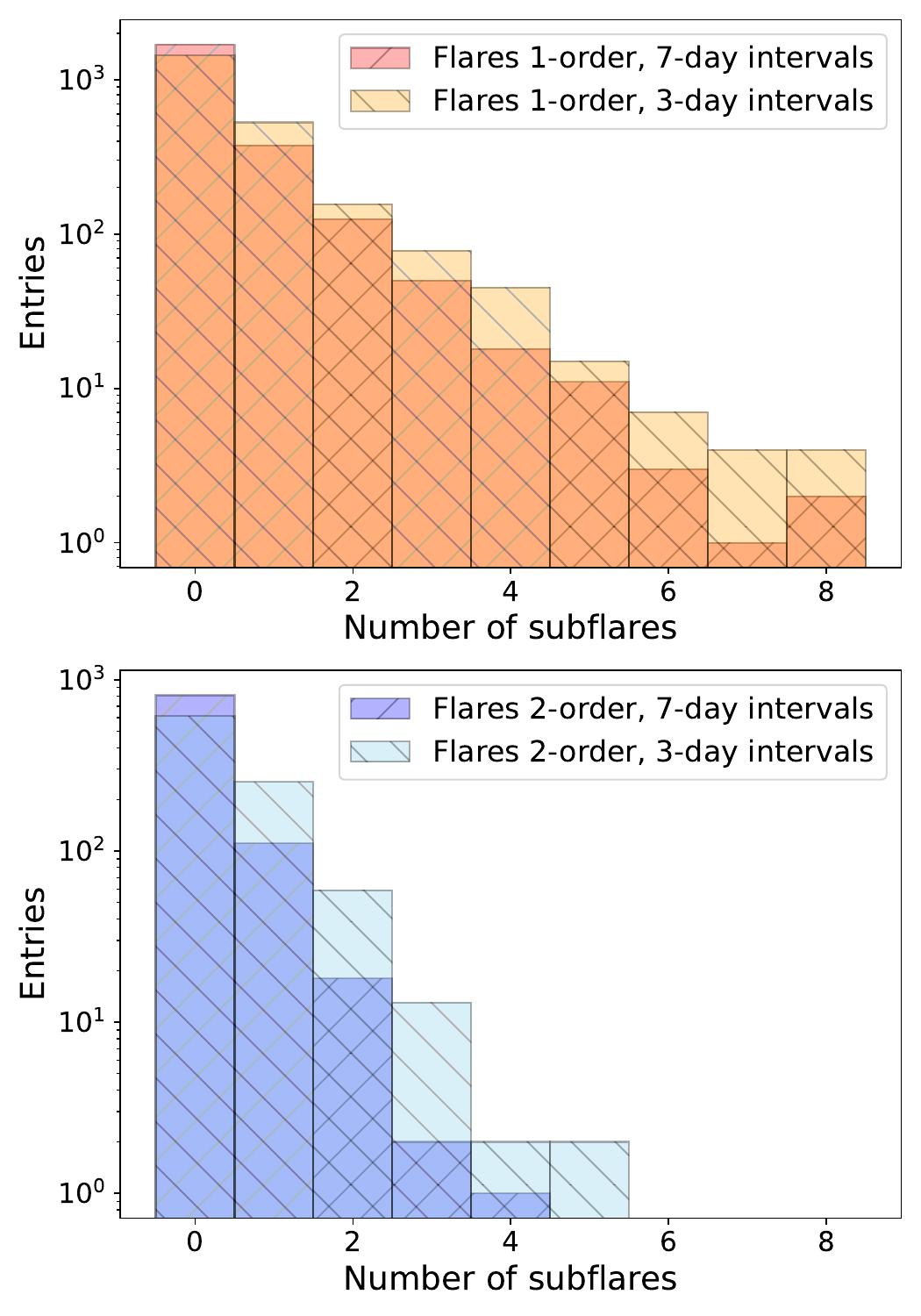}
    \end{subfigure}\hfill
    \begin{subfigure}[htbp]{0.33\textwidth}
        \centering
        \includegraphics[width=\textwidth]{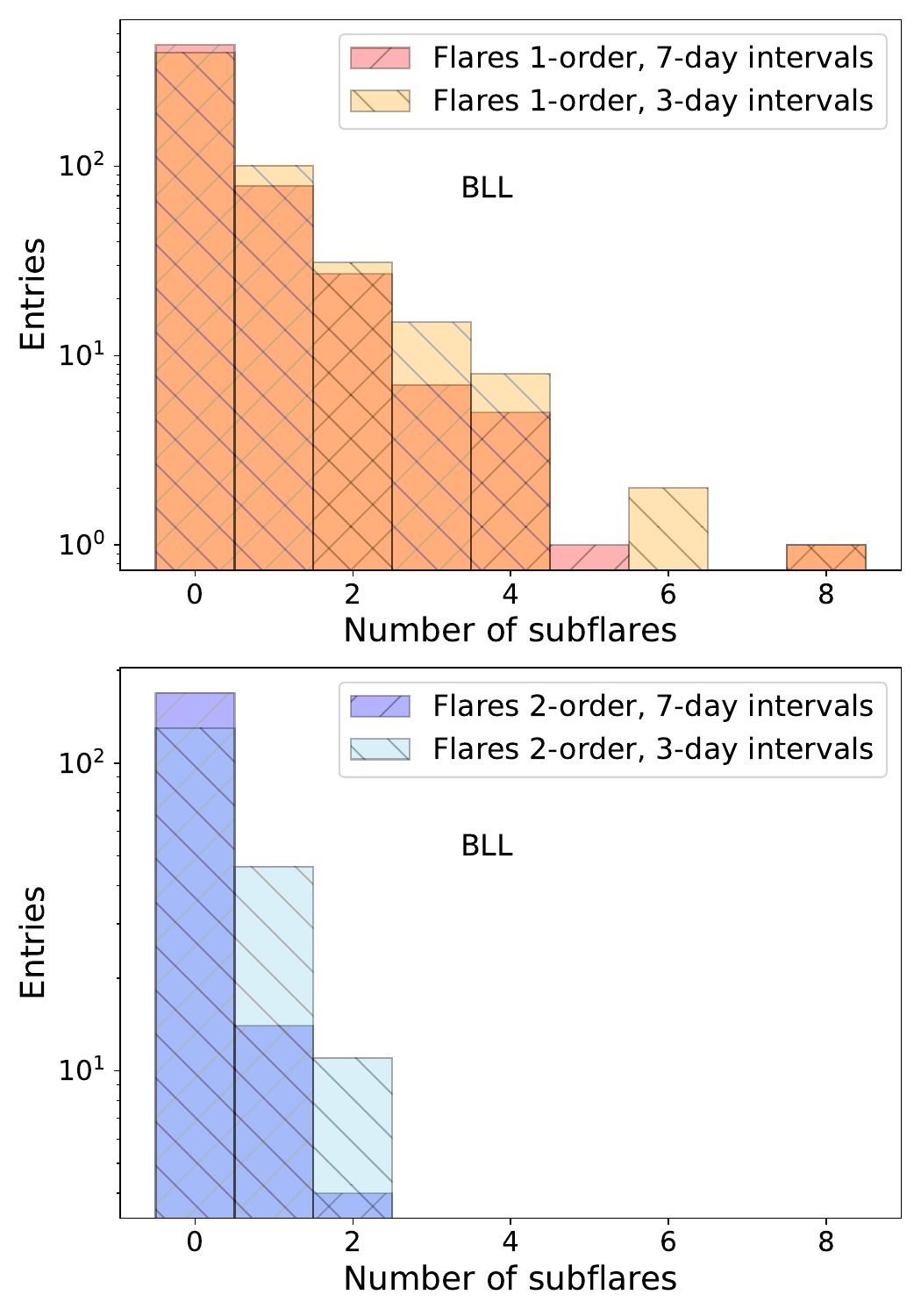}
    \end{subfigure}\hfill
    \begin{subfigure}[htbp]{0.33\textwidth}
        \centering
        \includegraphics[width=\textwidth]{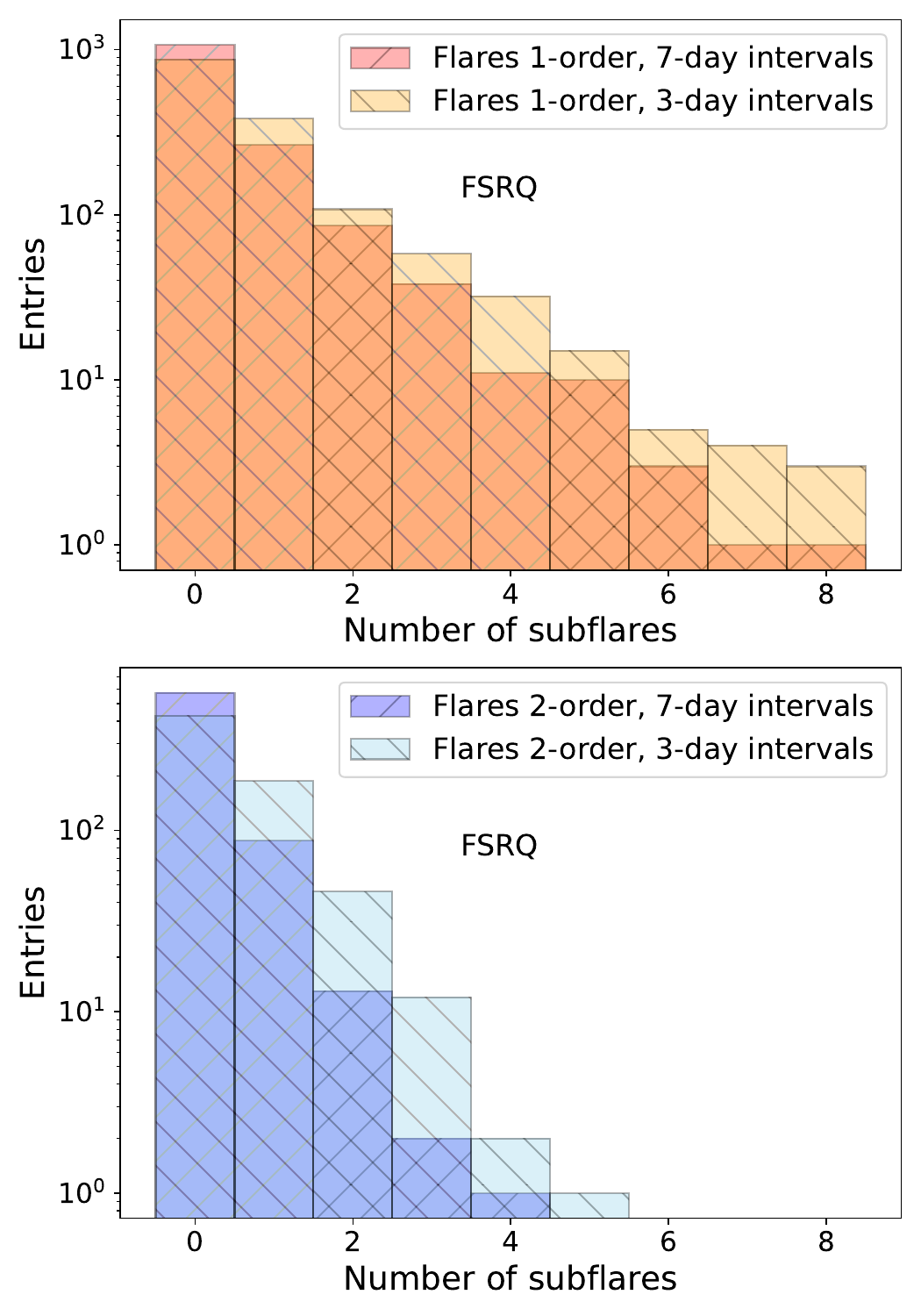}
    \end{subfigure}
    \caption{Distribution of subflares in 3-day and 7-day intervals for first-order (\textit{top row}) and second-order (\textit{bottom row}) flares in all $\gamma$-ray-emitting AGNs (\textit{left panels}), for those identified as or associated with BL Lacs (\textit{middle panels)}, and for those identified as or associated with FSRQs (\textit{right panels}).}
    \label{fig:fig9}
\end{figure*}

\subsection{Multi-scale}

The number of flares in 7-day binned light curves decreases as flare duration increases. 
This suggests that using shorter time bins could reveal additional short-duration flares that are partially hidden in weekly averages.
The numbers of subflares in 7-day and 3-day binning schemes characterize this behavior, revealing a finer structure in the scheme with tighter binning. 
Figure \ref{fig:fig9} shows the number of subflares in two different binning schemes for the entire source sample,
the BL Lac sources, and the FSRQ sources. The upper panels show the number of subflares present in first-order flares,
and the lower panels show the number in second-order flares. The figures for the entire source sample and for the FSRQ sample,
shown in the upper panel, demonstrate that the number of counts in the 3-day binning exceeds that in the 7-day binning for
first-order flares containing subflares. The corresponding figure for the BL Lac sample also shows the same trend
for first-order flares with 1, 2, 3, and 4 subflares, although the available statistics are too scarce to test cases with
more subflares. The figures shown in the lower panel demonstrate that the number of counts in the 3-day binning exceeds
that in the 7-day binning for all second-order flares containing subflares. Thus, findings on substructure
in first- and second-order flares suggest that higher time-resolution binning reveals finer temporal details within flares.

Findings on substructure in first- and second-order flares suggest that higher time-resolution binning reveals finer temporal details within flares.
This behavior is reminiscent of self-similar structures observed in certain natural phenomena. For example, when a coastline is observed with higher resolution,
it reveals a finer substructure and complexity, yet its fundamental shape and character remain essentially unchanged \citep[][]{Mandelbrot1967}.
Such systems do not possess a single characteristic scale; instead, similar patterns emerge over a range of observational scales.
A similar effect may occur in $\gamma$-ray light curves of blazars when flares exhibit scale invariance, as suggested by the distributions in
Figs. \ref{fig:fig1} and \ref{fig:fig2}.

\section{Discussion}

This section describes the $\gamma$-ray flares and their probabilistic behavior in the context of SOC.
It also provides an explanation of the absence of short-term memory during flares and explores the consequences of interpreting the
power spectral density (PSD) of blazars from previous works as a superposition of flares.
Finally, it discusses the flare observed from TXS 0506+056, associated with the neutrino event IC170922A, in the context of a hierarchical flare framework.

\subsection{Behavior consistent with SOC}

In classical SOC systems \citep[e.g., BTW sandpile, Drossel-Schwabl forest-fire, earthquake models; see][]{Bak, Drossel1992}, the duration of events (the time it takes for
an avalanche/relaxation event to last) follows a power law. Each avalanche is the result of a chain reaction in which elements of
the system (such as grains, trees, or stress sites) accumulate the load. When the threshold at a site is exceeded, that site topples and
redistributes load to its neighbors. The power-law distribution of durations arises from scale-free avalanche dynamics, since
temporal correlations extend across scales at the critical point. In this context, multiple blobs in different jets
with scale-free underlying processes lead to heterogeneous flare durations. This is because a broad distribution of blob speeds or orientations
can lead to broad, approximately power-law-distributed flare durations. Even if all blobs intrinsically emit on similar timescales,
the observed durations vary widely because of Doppler boosting. A broad range of blob properties and interactions plays a role similar to scale-free cascades in SOC, producing power-law-like flare durations.

On the other hand, in classical SOC systems with a constant uncorrelated slow drive, waiting times are not power-law distributed but approximately exponential, consistent with a  Poisson process. This is because events occur whenever the drive randomly triggers them.
However, SOC-inspired models of seismicity, solar flares, and neuronal avalanches show power-law
distributions for the event durations and waiting times \citep[e.g.,][]{olami92, norman2001, Lombardi2012}. The difference between the Poisson and power-law models can be
explained by the fact that large events mimic power-law waiting times, because the system needs time to recharge.
The result for waiting times between large blazar flares is conceptually the same as waiting times between large avalanches in the BTW sandpile model
(or between large fires in the forest-fire model). Large events create long-lived memory, even if the small-event process is Poissonian.
Many systems that exhibit SOC can thus display power-law distributions in event durations and waiting times.

\subsection{Unpredictability of flaring states}

When flaring events follow a hard power-law distribution, their predictability becomes fundamentally constrained.
In general, when the power-law index $\alpha$ of the PDF is less than 3, the past data do not constrain future flares.
After a long quiet interval, the chance of a flare is not reduced. Forecasts of when the next flare occurs
and when the ongoing flare ceased become uncertain or undefined.
Prediction is intrinsically limited because of non-ergodicity, that is, when the ensemble average does not equal the time average,
so historical data do not reflect future expectations. 
Two aspects are fundamentally unpredictable: (a) when major events occur and (b) how long each event lasts.
This unpredictability is structural, not fixable with better models.
This fundamental constraint can explain why forecasting of \textit{Fermi}-LAT blazar light curves is imprecise.

The BTW sandpile, originally proposed with the idea that it might underlie $1/f$ noise in nature, produces a power-law decay
in the PSD.
This mirrors the scale-free behavior in the distributions of avalanche durations and sometimes waiting times.
The spectrum itself is predictable, but individual events are not. There is no preferred timescale that would permit a reliable
deterministic prediction of the next large avalanche, its duration, and its waiting time. This behavior is reminiscent of that of blazar $\gamma$-ray flares,
which the SOC framework might explain.
For $\gamma$-ray astronomers, the unpredictability of durations and waiting times means that there is always
a chance to find an extreme event in a new dataset and the accumulation of new data is, in turn, essential for detecting catastrophic
events (Mandelbrot's ``Noah Effects'').

\subsection{Lack of short-term memory}

Light-travel-time effects mainly shape the temporal profile of a flare (rise + decay). Even if the acceleration of the electrons in the entire plasma blob occurred at the same instant (in their rest frame), the observer would not see the emission all at once. It is because the emitting
region has a finite size and moves relativistically toward us. Light from different parts of the region arrives at different times.
When a shock enters a blob of plasma, it energizes only a small part of the blob at first.
As the shock moves forward,
more of the blob starts emitting. Photons from the front of the region reach us first and photons from behind reach us later.
The rising part of a flare is due to the growth of emitting volume. After the shock leaves the blob, the emitting volume shrinks and the number
of high-energy electrons decreases. The falling part of a blazar flare occurs because the last photons produced in the back of the emitting region must travel a longer distance to reach the observer, so they arrive later even though the region is moving toward us. The evolution of the emitting volume contributes to shaping the overall rise and decay profile of a blazar flare.

A system exhibits short-term memory if its emission at time $t$ depends on its recent past at time $t-\Delta t$ over small time lags $\Delta t$. The analysis based on
permutation entropy shows that blazar jets do not behave this way during flares. If high-energy electrons lose energy through synchrotron and
inverse-Compton radiation on timescales from minutes to hours, then the electrons cool faster than the flare evolves.
The emission at time $t$, thus, depends only on freshly accelerated electrons, not on electrons from earlier times.
Inside the jet, shock compression, magnetic reconnection, turbulent cells,
and random Doppler factor changes govern magnetic fields and particle acceleration.
These regions behave like numerous independent emission sites. Their fluctuations are random and uncorrelated.
This randomness erases any temporal correlation. Because the blob is moving at nearly the speed of light, transverse regions inside it cannot communicate during the flare, and the emitting zone acts like many independent patches. Even though geometric effects produce a flare shape (rise, peak, and decay),
the internal physics of the plasma does not preserve correlations on short timescales. Short-term memory is absent during flares because cooling, turbulence, and causal disconnection erase any time correlations within the emitting plasma.

\subsection{PSD in flare systems}

The $\gamma$-ray PSDs of blazars typically follow flicker- or red-noise laws, with indices around 1-2 \citep[e.g.,][]{Abdo2010, Bhatta2020}.
The observed flicker/red noise likely reflects the interplay of multiple
variability drivers. The physics in a blazar does not produce a narrow-band variability, but a continuum of timescales from seconds to years.
Each variability driver, such as shock interactions, turbulent cells, and magnetic reconnection, operates at once and contributes variability
on different timescales. When these multiple power laws overlap, their sum produces a smooth, broadband PSD with a flicker/red-noise slope.
This outlines why flicker/red noise is universal and largely independent of the specific details of individual flares.
The concept of self-organized criticality was initially proposed to explain ubiquitous flicker noise \citep{Bak}. A blazar's gamma-ray light curve with many flares may provide an example of such a self-organized system.
Because flares can last from minutes to weeks, long flares produce the low-frequency power and short flares produce the high-frequency power.
If individual flares span a wide range of timescales, originate from multi-scale jet processes (shocks, turbulence, and magnetic reconnection),
and occur frequently enough for their light curves overlap, then their superposition naturally produces a smooth flicker/red-noise PSD.
This mechanism can plausibly explain the similar PSD slopes observed in many blazars. 

The PSD follows from the distribution of flares in duration and fluence as functions of time. If both of these functions are a power law,
$P(T)\propto T^{-\alpha}$ and $F(T)\propto T^{\delta}$. Let $s_\mathrm{T} (t)$ be the light curve of an individual flare of duration
$T$ and amplitude $A(T)$. Given $F(T)\propto T^{\delta}$ and
$F(T)=\int s_T dt$, $(A(T))^2\propto T^{2\delta-2}$. For simplicity, assuming the exponential shape of a flare
$s_\mathrm{T}=A(T) \exp(-t/T)$, where $t>0$,
the PSD of an individual flare is $|\tilde{s_\mathrm{T}}|^2=(A(T))^2\times T^2/(1+2\pi f T)^2$ or, after substitution,
$|\tilde{s_\mathrm{T}}|^2=T^{2\delta-2}/(4\pi^2 f^2)$, in the high-frequency case of $f T\gg 1$. The PSD integrated over many flares
is $S(f)\propto f^{-2} T^{2\delta-\alpha-1}$. Given that flares with durations $T\sim 1/f$ dominate the contribution at frequency $f$,
the full PSD is $S(f)\propto f^{-(3-\alpha+(2\delta-2))}$.
Note that the fluence depends much more strongly on the Doppler factor of the blobs than the duration does, leading to larger intrinsic scatter and making the latter more difficult to constrain in population studies.
Under the natural assumption $F(T)\propto T$ (that is, $\delta=1$), the PSD then scales as $S(f)\propto f^{-3+\alpha}$. Under this assumption, the measured value of $\alpha$, which is close to 2, results in a PSD corresponding to flicker noise $S(f)\propto f^{-1}$.

\subsection{Intrinsic versus lensing-induced tail excess}

In blazar $\gamma$-ray light curves, a pure log-normal flux distribution indicates that a single multiplicative process dominates the variability.
A handful of blazars show an excess of events in the high-flux tail beyond what a log-normal distribution predicts, demonstrating that a single multiplicative process cannot produce the observed variability.
Instead, it implies contributions from additional physical mechanisms, such as strong magnetic reconnection events, rare powerful shocks, intermittent episodes of highly efficient particle acceleration, or the presence of mini-jets within jets.
This leads to a two-component flux distribution consisting of a log-normal bulk and a high-flux tail, the latter being associated with rare, strong events.
Flux enhancement may also arise from episodic increases in turbulence or magnetic energy density, as well as from the Doppler-factor boosts produced
by intermittently aligned emitting zones or possible substructures within the jet. Taken together, these phenomena suggest occasional transitions
into qualitatively different emission regimes that the stochastic process that causes the bulk of the distribution cannot explain.

PKS 1830-211 is one of the blazars that exhibits an excess of high-flux events relative to a log-normal distribution.
This excess occurs during the time interval of the brightest (first-order) $\gamma$-ray flare in PKS 1830-211, between MJD 58379-58945,
which encompasses two second-order flares (MJD 58554-58624 and MJD 58701-58799).
In this source, the interpretation is more complex than for an unlensed blazar because gravitational lensing introduces additional pathways for variability \citep[e.g.,][]{Barnacka, Neronov, Buson}.
A foreground spiral galaxy at redshift z=0.89 strongly lenses PKS 1830-211, and its stars can produce microlensing and selectively magnify
the emission. Microlensing can produce rare, large-amplitude events that deviate from a log-normal distribution.
Heavy tails in the flux distribution may arise when the source crosses microlensing caustics \citep[][]{Neronov},
producing abrupt magnification peaks. Unlike most blazars, lensing effects in PKS 1830-211 may be strong enough to
significantly enhance the flux distribution tail.
Although the magnification ratio varies in time in the $\gamma$-ray band in the range 2-7, as reported by \citet[][]{Neronov}, and exceeds the $\approx1.5$ ratio measured in the radio band \citep[][]{Lovell}, the most recent findings \citep[][]{Buson} indicated a nearly constant $\gamma$-ray magnification ratio of $\lesssim 1.8$, which is consistent with that in the radio band. This suggests that the events populating the heavy tail are more likely intrinsic to the jet and are not dominated by lensing.

\subsection{Possible LCR associations with IceCube alert tracks}

The IceCube neutrino event IC 170922A, which has a high reconstructed energy of 264 TeV, was
suggested to be associated with a $\gamma$-ray flare of the blazar TXS 0506+056 \citep[][]{IC170922A}.
In the hierarchical framework introduced in the present work, IC 170922A falls within the time interval of a second-order flare of TXS 0506+056
lasting 12 weeks, from 14 August 2017 to 6 November 2017. 
A first-order flare lasting 2.8 years, from 2 January 2017 to 14 October 2019, encompasses this second-order flare.
This section explores the spatial and temporal associations of neutrinos with LCR blazars.

This work uses the IceCube event catalog of alert tracks \citep[IceCat-1;][]{IceCat}. IceCat-1 includes 275 neutrino track-like neutrino
events collected between 2011 and 2020. For each neutrino event, the catalog provides the reconstruction energy, the direction,
the spatial uncertainty in the reconstructed alert location, and the signalness (the probability that the event is astrophysical in origin). The majority of these neutrino events (266 out of 275) lie within the declination band $-30^{\circ}<\mathrm{Dec}<60^{\circ}$, with
a strong density increase 
near the celestial equator in the northern hemisphere \citet[][]{IceCat}. A total of 96 out of the 275 events
fall within the narrower declination band $0^{\circ}<\mathrm{Dec}<10^{\circ}$. The ratio of the average neutrino event density in this narrow band to
that in the remaining part of the declination band $-30^{\circ}<\mathrm{Dec}<60^{\circ}$ is about four.\footnote{$(96/3580)/((266-96)/(28200-3580))\approx4$, where 3580 deg$^2$ and 28200 deg$^2$ are the sky areas of the corresponding declination bands.}

Given this density increase, arising from the declination-dependent sensitivity of IceCube, this work focuses on the declination band $0^{\circ}<\mathrm{Dec}<10^{\circ}$.
Because spatial uncertainties are typically smaller for events of higher energy or higher signalness, this analysis applies an energy cut of $E>200$ TeV to avoid events with large spatial uncertainties, most notably, IC160924A, IC170105A, IC181120A, and IC190619A, which have reconstructed energies between 188 TeV and 199 TeV.
Accounting for reconstruction spatial uncertainty, the selection includes neutrino events whose 90\% uncertainty likelihood contours
lie within or intersect this declination band, yielding a sample of 21 high-energy neutrino events.

Only two blazars in the LCR, 4FGL J0509.4+0542 and 4FGL J1504.4+1029, fall within the 90\% uncertainty likelihood
contours of the 21 selected high-energy neutrino events, specifically IC170922A and IC190730A.
These blazars, known as TXS 0506+056 and PKS 1502+106, have both been noted for this coincidence, with PKS 1502+106 also discussed in the literature \citep[e.g.,][]{Rodrigues2021, Oikonomou2021}.~\footnote{The neutrino event IC190730A, with a declination of 10.77$^{\circ}$, which is spatially coincident with PKS 1502+106, lies partially outside the 10$^{\circ}$-wide declination band. However, the occurrence of such events (see also
IC131014A) follows statistical expectations.} A total of 131 LCR blazars fall within the declination band $0^{\circ}<\mathrm{Dec}<10^{\circ}$, close to the 132.4 expected from a uniform distribution of LCR blazars across the sky, providing a representative sample for cross-correlation.
Accounting for their 90\% spatial uncertainty contours, the 21 selected high-energy neutrino events enclose
a total area of 75.5 deg$^2$.
Within this area, the expected number of LCR blazars  is 2.76, implying a substantial 76\% probability of finding two or more LCR blazars projected onto these contours purely by chance.

However, in the sample of 21 events, individual spatial uncertainties vary widely. IC140705A has the largest spatial uncertainty, with its 90\% spatial contour corresponding to 13.5 deg$^2$.
Of IC170922A and IC190730A, the latter has a spatial uncertainty area 3.6 times larger than the former.
A total of 17 neutrino events out of the 21 have spatial uncertainty areas smaller than or equal to that of IC190730A.
Collectively, these 17 events enclose a total area of 41.6 deg$^2$, within which the expected number of LCR blazars is 1.52.
The probability of finding two or more LCR blazars projected onto these contours by chance is 45\%.
Finally, focusing on the subset of well-localized events, seven of the 21 events have spatial uncertainty areas smaller than or equal to that of IC170922A.
Collectively, they enclose a total area of 6.7 deg$^2$, yielding the expected number of LCR blazars is 0.24.
The corresponding probability of finding one or more LCR blazars projected onto this area by chance is 22\%, which is the lowest of the three, but still modest.
The angular distance between the central position of IC170922A as reported in \mbox{IceCat-1} and that of 4FGL J0509.4+0549 is only 0.11$^{\circ}$, significantly smaller than the aforementioned 90\% spatial uncertainty.
This implies that the probability estimate based on this 90\% spatial uncertainty provides an upper limit.

The following analysis evaluates the hypothesis that IC170922A is temporally coincident with a $\gamma$-ray flare from TXS~0506+056. 
It uses two sums of flare durations, calculated separately over all first-order and second-order flares occurring in LCR blazars within the declination band $0^{\circ}<\mathrm{Dec}<10^{\circ}$. 
It then compares these sums with the total observing time of these blazars. The probabilities that IC170922A is temporally
coincident with first-order and second-order $\gamma$-ray flares are 3.8\% and 0.3\%, respectively, suggesting that 
the observed coincidence may not be solely due to chance, particularly for second-order flares.
Notably, these temporal probabilities, together with the spatial chance coincidences, provide stronger evidence for a physical association, underscoring the importance of temporal studies.
This may indicate a potential connection between the production of higher-order-$\gamma$-ray flares and neutrino emission.
By contrast, IC190730A falls within a quiescent state of  PKS 1502+106; however, the chance for their spatial association is less significant.

The IceCat-1 catalog includes neutrino events up to the end of 2020. The IceCube neutrino track alert IC220225A, with an energy of $\sim$150 TeV \citep[][]{Garrappa2022, Eppel2026} and which falls within the $0^\circ\text{--}10^\circ$ declination band, is worth mentioning due to its spatial coincidence with the blazar PKS 0215+015 (4GL J0217.8+0144). In the context of temporal associations, this event temporally coincides with a second-order $\gamma$-ray flare from the blazar PKS 0215+015 in the presented flare catalog, lasting for about four months. This neutrino event has spatial uncertainties that are 9.5 and 2.6 times larger than those
for IC170922A and IC190730A, respectively, resulting in a weaker spatial association.
The accumulation of more neutrino events will enable a more robust test of the proposed association between higher-order $\gamma$-ray flares and neutrino emission.

\section{Summary}

This paper presents a catalog of hierarchically augmented \textit{Fermi}-LAT flares.
The procedure with which we constructed the catalog applied the Bayesian-block method to $\gamma$-ray light curves of blazars reported in the LCR.
Recursive temporal segmentation results in hierarchically ordered flares.
The catalog lists a broad set of parameters extracted from these light curves, providing a detailed characterization of the flares.
This study systematically investigated the distributions of these parameters and tested their consistency with physically motivated theoretical models, yielding the following results:

(1) Flare duration and flare waiting time tend to follow power-law distributions, supporting models analogous to self-organized criticality.
(2) Hard power-law indices of the flare duration and flare waiting-time distributions imply a fundamental unpredictability of flares.
(3) Many flares appear in clusters, suggesting that a Bernoulli stopping process segments the light curves.
(4) The flare shapes are roughly symmetric, which might be consistent with a light-travel-time interpretation.
(5) FSRQ sources show a higher proportion of second-order flares than BL Lac sources show, indicating that higher-order flares contribute a larger fraction of the total fluence in FSRQs.
(6) The fluence distributions for first- and second-order short flares follow similar log-normal functions. This is consistent with a common origin.
(7) Several blazars display extreme events that lie beyond log-normal flux distributions and occur during flares.
(8) The absence of short-term memory in flares indicates that cooling, turbulence, and causal disconnection erase any correlation within the emitting plasma.
(9) The multi-scale analysis revealed finer substructure at higher temporal resolution, which is consistent with a scale-invariance behavior.
(10) The low probability that the neutrino event IC170922A coincides by chance with a second-order $\gamma$-ray flare from TXS 0506+056 suggests a potential link between higher-order $\gamma$-ray flares and neutrino emission.

\section*{Data availability}
\label{data}

The catalog of hierarchically augmented \textit{Fermi}-LAT flares, along with cleaned light curves with flare times indicated, is publicly available in text format at \url{https://doi.org/10.5281/zenodo.23039054}.

\begin{acknowledgements}
This work was supported by the European Research Council, ERC Starting grant MessMapp, under contract no. 949555, and by the German Science Foundation DFG, research grant 'Relativistic Jets in Active Galaxies' (FOR 5195, grant No. 443220636).
\end{acknowledgements}


\begin{thebibliography}{69}
\expandafter\ifx\csname natexlab\endcsname\relax\def\natexlab#1{#1}\fi

\bibitem[{{Abbasi} {et~al.}(2023){Abbasi}, {Ackermann}, {Adams}, {Agarwalla},
  {Aguilar}, {Ahlers}, \& {Alameddine}}]{IceCat}
{Abbasi}, R., {Ackermann}, M., {Adams}, J., {et~al.} 2023, \apjs, 269, 25

\bibitem[{{Abdo} {et~al.}(2010){Abdo}, {Ackermann}, {Ajello}, {Antolini},
  {Baldini}, {Ballet}, \& {Barbiellini}}]{Abdo2010}
{Abdo}, A.~A., {Ackermann}, M., {Ajello}, M., {et~al.} 2010, \apj, 722, 520

\bibitem[{{Abdo} {et~al.}(2011){Abdo}, {Ackermann}, {Ajello}, {Baldini},
  {Ballet}, {Barbiellini}, \& {Bastieri}}]{Sun2011}
{Abdo}, A.~A., {Ackermann}, M., {Ajello}, M., {et~al.} 2011, \apj, 734, 116

\bibitem[{{Abdollahi} {et~al.}(2020){Abdollahi}, {Acero}, {Ackermann},
  {Ajello}, {Atwood}, {Axelsson}, \& {Baldini}}]{4FGL2020}
{Abdollahi}, S., {Acero}, F., {Ackermann}, M., {et~al.} 2020, \apjs, 247, 33

\bibitem[{{Abdollahi} {et~al.}(2023){Abdollahi}, {Ajello}, {Baldini}, {Ballet},
  {Bastieri}, {Becerra Gonzalez}, \& {Bellazzini}}]{LCR2023}
{Abdollahi}, S., {Ajello}, M., {Baldini}, L., {et~al.} 2023, \apjs, 265, 31,
  \hfill\break\url{https://fermi.gsfc.nasa.gov/ssc/data/access/lat/LightCurveRepository/}

\bibitem[{{Ackermann} {et~al.}(2011){Ackermann}, {Ajello}, {Allafort},
  {Antolini}, {Atwood}, {Axelsson}, \& {Baldini}}]{Ackermann2011}
{Ackermann}, M., {Ajello}, M., {Allafort}, A., {et~al.} 2011, \apj, 743, 171

\bibitem[{{Ahnen} {et~al.}(2017){Ahnen}, {Ansoldi}, {Antonelli}, {Arcaro},
  {Babi{\'c}}, {Banerjee}, \& {Bangale}}]{2017IC310}
{Ahnen}, M.~L., {Ansoldi}, S., {Antonelli}, L.~A., {et~al.} 2017, \aap, 603,
  A25

\bibitem[{{Ajello} {et~al.}(2020){Ajello}, {Angioni}, {Axelsson}, {Ballet},
  {Barbiellini}, {Bastieri}, \& {Becerra Gonzalez}}]{4LAC}
{Ajello}, M., {Angioni}, R., {Axelsson}, M., {et~al.} 2020, \apj, 892, 105

\bibitem[{{Aschwanden}(2025{\natexlab{a}})}]{Aschwanden}
{Aschwanden}, M. 2025{\natexlab{a}}, {Scaling Laws in Astrophysics.
  Self-Organized Criticality Systems} (Cambridge University Press)

\bibitem[{{Aschwanden}(2025{\natexlab{b}})}]{Aschwanden2}
{Aschwanden}, M.~J. 2025{\natexlab{b}}, \apj, 980, 209

\bibitem[{{Aschwanden} \& {Araujo}(2026)}]{Aschwanden1}
{Aschwanden}, M.~J. \& {Araujo}, A. 2026, \apjl, 999, L28

\bibitem[{{Atwood} {et~al.}(2009){Atwood}, {Abdo}, {Ackermann}, {Althouse},
  {Anderson}, {Axelsson}, {Baldini}, \& {Ballet}}]{Atwood2009}
{Atwood}, W.~B., {Abdo}, A.~A., {Ackermann}, M., {et~al.} 2009, \apj, 697, 1071

\bibitem[{{Bak} {et~al.}(1990){Bak}, {Chen}, \& {Tang}}]{Bak1990}
{Bak}, P., {Chen}, K., \& {Tang}, C. 1990, Physics Letters A, 147, 297

\bibitem[{{Bak} {et~al.}(1987){Bak}, {Tang}, \& {Wiesenfeld}}]{Bak}
{Bak}, P., {Tang}, C., \& {Wiesenfeld}, K. 1987, \prl, 59, 381

\bibitem[{{Ballet} {et~al.}(2020){Ballet}, {Burnett}, {Digel}, \&
  {Lott}}]{Ballet2020}
{Ballet}, J., {Burnett}, T.~H., {Digel}, S.~W., \& {Lott}, B. 2020, arXiv
  e-prints, arXiv:2005.11208

\bibitem[{{Bandt} \& {Pompe}(2002)}]{Bandt2002}
{Bandt}, C. \& {Pompe}, B. 2002, \prl, 88, 174102

\bibitem[{{Barnacka} {et~al.}(2015){Barnacka}, {Geller}, {Dell'Antonio}, \&
  {Benbow}}]{Barnacka}
{Barnacka}, A., {Geller}, M.~J., {Dell'Antonio}, I.~P., \& {Benbow}, W. 2015,
  \apj, 809, 100

\bibitem[{{Bhatta} \& {Dhital}(2020)}]{Bhatta2020}
{Bhatta}, G. \& {Dhital}, N. 2020, \apj, 891, 120

\bibitem[{{B{\l}a{\.z}ejowski} {et~al.}(2005){B{\l}a{\.z}ejowski}, {Blaylock},
  {Bond}, {Bradbury}, {Buckley}, {Carter-Lewis}, \& {Celik}}]{Blazejowski2005}
{B{\l}a{\.z}ejowski}, M., {Blaylock}, G., {Bond}, I.~H., {et~al.} 2005, \apj,
  630, 130

\bibitem[{{B{\"o}ttcher} \& {Chiang}(2002)}]{Boettcher2002b}
{B{\"o}ttcher}, M. \& {Chiang}, J. 2002, \apj, 581, 127

\bibitem[{{B{\"o}ttcher} \& {Dermer}(2002)}]{Boettcher2002a}
{B{\"o}ttcher}, M. \& {Dermer}, C.~D. 2002, \apj, 564, 86

\bibitem[{{Burd} {et~al.}(2021){Burd}, {Kohlhepp}, {Wagner}, {Mannheim},
  {Buson}, \& {Scargle}}]{Burd2021}
{Burd}, P.~R., {Kohlhepp}, L., {Wagner}, S.~M., {et~al.} 2021, \aap, 645, A62

\bibitem[{{Buson} {et~al.}(2025){Buson}, {De Toma}, {Larsson}, {Cheung},
  {Cristarella Orestano}, {Ciprini}, {Spingola}, {Razzano}, {Dominguez},
  {Ajello}, \& {Cutini}}]{Buson}
{Buson}, S., {De Toma}, M., {Larsson}, S., {et~al.} 2025, arXiv e-prints,
  arXiv:2511.19419

\bibitem[{{Cerruti}(2025)}]{Cerruti2025}
{Cerruti}, M. 2025, \aap, 698, A101

\bibitem[{{Cross} \& {Hohenberg}(1993)}]{Cross1993}
{Cross}, M.~C. \& {Hohenberg}, P.~C. 1993, Reviews of Modern Physics, 65, 851

\bibitem[{{D'Ammando} {et~al.}(2012){D'Ammando}, {Orienti}, {Finke}, {Raiteri},
  {Angelakis}, {Fuhrmann}, {Giroletti}, {Hovatta}, {Max-Moerbeck}, {Perkins},
  {Readhead}, {Richards}, {Stawarz}, \& {Donato}}]{DAmmando}
{D'Ammando}, F., {Orienti}, M., {Finke}, J., {et~al.} 2012, \mnras, 426, 317

\bibitem[{{Drossel} \& {Schwabl}(1992)}]{Drossel1992}
{Drossel}, B. \& {Schwabl}, F. 1992, \prl, 69, 1629

\bibitem[{{Eppel} {et~al.}(2026){Eppel}, {Kadler}, {Ros}, {Benke}, {Debbrecht},
  {Eich}, {Edwards}, {Giroletti}, {Gokus}, {H{\"a}mmerich},
  {He{\ss}d{\"o}rfer}, {Janssen}, {Kim}, {Kirchner}, {Kovalev}, {Krichbaum},
  {Ojha}, {Paraschos}, {R{\"o}sch}, {Schulga}, {Sinapius}, \&
  {Stevens}}]{Eppel2026}
{Eppel}, F., {Kadler}, M., {Ros}, E., {et~al.} 2026, \aap, 708, A326

\bibitem[{{Garrappa} {et~al.}(2022){Garrappa}, {Buson}, {Cheung}, \&
  {Sinapius}}]{Garrappa2022}
{Garrappa}, S., {Buson}, S., {Cheung}, C.~C., \& {Sinapius}, J. 2022, The
  Astronomer's Telegram, 15243, 1

\bibitem[{{Ghisellini} {et~al.}(2009){Ghisellini}, {Maraschi}, \&
  {Tavecchio}}]{Ghisellini2009}
{Ghisellini}, G., {Maraschi}, L., \& {Tavecchio}, F. 2009, \mnras, 396, L105

\bibitem[{{Ghisellini} {et~al.}(2017){Ghisellini}, {Righi}, {Costamante}, \&
  {Tavecchio}}]{Ghisellini2017}
{Ghisellini}, G., {Righi}, C., {Costamante}, L., \& {Tavecchio}, F. 2017,
  \mnras, 469, 255

\bibitem[{{Graff} {et~al.}(2008){Graff}, {Georganopoulos}, {Perlman}, \&
  {Kazanas}}]{Graff2008}
{Graff}, P.~B., {Georganopoulos}, M., {Perlman}, E.~S., \& {Kazanas}, D. 2008,
  \apj, 689, 68

\bibitem[{{Gulati} {et~al.}(2024){Gulati}, {Bhattacharya}, \&
  {Sreekumar}}]{Gulati}
{Gulati}, S., {Bhattacharya}, D., \& {Sreekumar}, P. 2024, \apj, 977, 9

\bibitem[{{Hovatta} \& {Lindfors}(2019)}]{Hovatta2019}
{Hovatta}, T. \& {Lindfors}, E. 2019, \nar, 87, 101541

\bibitem[{{IceCube Collaboration} {et~al.}(2018{\natexlab{a}}){IceCube
  Collaboration}, {Aartsen}, {Ackermann}, {Adams}, {Aguilar}, {Ahlers},
  {Ahrens}, \& {Al Samarai}}]{IC170922A}
{IceCube Collaboration}, {Aartsen}, M.~G., {Ackermann}, M., {et~al.}
  2018{\natexlab{a}}, Science, 361, eaat1378

\bibitem[{{IceCube Collaboration} {et~al.}(2018{\natexlab{b}}){IceCube
  Collaboration}, {Aartsen}, {Ackermann}, {Adams}, {Aguilar}, {Ahlers}, \&
  {Ahrens}}]{IceCube2018}
{IceCube Collaboration}, {Aartsen}, M.~G., {Ackermann}, M., {et~al.}
  2018{\natexlab{b}}, Science, 361, eaat1378

\bibitem[{{Kushwaha} {et~al.}(2017){Kushwaha}, {Sinha}, {Misra}, {Singh}, \&
  {de Gouveia Dal Pino}}]{Kushwaha2017}
{Kushwaha}, P., {Sinha}, A., {Misra}, R., {Singh}, K.~P., \& {de Gouveia Dal
  Pino}, E.~M. 2017, \apj, 849, 138

\bibitem[{{Liu} {et~al.}(2023){Liu}, {Xue}, {Wang}, {Tan}, \&
  {B{\"o}ttcher}}]{Liu2023}
{Liu}, R.-Y., {Xue}, R., {Wang}, Z.-R., {Tan}, H.-B., \& {B{\"o}ttcher}, M.
  2023, \mnras, 526, 5054

\bibitem[{Lombardi {et~al.}(2012)Lombardi, Herrmann, Perrone-Capano, Plenz, \&
  de~Arcangelis}]{Lombardi2012}
Lombardi, F., Herrmann, H.~J., Perrone-Capano, C., Plenz, D., \& de~Arcangelis,
  L. 2012, Physical Review Letters, 108, 228703

\bibitem[{{Lovell} {et~al.}(1998){Lovell}, {Jauncey}, {Reynolds}, {Wieringa},
  {King}, {Tzioumis}, {McCulloch}, \& {Edwards}}]{Lovell}
{Lovell}, J.~E.~J., {Jauncey}, D.~L., {Reynolds}, J.~E., {et~al.} 1998, \apjl,
  508, L51

\bibitem[{{Mandelbrot}(1967)}]{Mandelbrot1967}
{Mandelbrot}, B. 1967, Science, 156, 636

\bibitem[{Mandelbrot(1997)}]{Mandelbrot1998}
Mandelbrot, B.~B. 1997, Fractals and Scaling in Finance: Discontinuity,
  Concentration, Risk, Selecta Volume E (New York: Springer)

\bibitem[{{Mandelbrot} \& {Wallis}(1968)}]{Mandelbrot1968}
{Mandelbrot}, B.~B. \& {Wallis}, J.~R. 1968, Water Resources Research, 4, 909

\bibitem[{{Markovi{\'c}} \& {Gros}(2014)}]{Markovic2014}
{Markovi{\'c}}, D. \& {Gros}, C. 2014, \physrep, 536, 41

\bibitem[{{Mattox} {et~al.}(1996){Mattox}, {Bertsch}, {Chiang}, {Dingus},
  {Digel}, {Esposito}, {Fierro}, {Hartman}, {Hunter}, {Kanbach}, {Kniffen},
  {Lin}, {Macomb}, {Mayer-Hasselwander}, {Michelson}, {von Montigny},
  {Mukherjee}, {Nolan}, {Ramanamurthy}, {Schneid}, {Sreekumar}, {Thompson}, \&
  {Willis}}]{Mattox96}
{Mattox}, J.~R., {Bertsch}, D.~L., {Chiang}, J., {et~al.} 1996, \apj, 461, 396

\bibitem[{{Meyer} {et~al.}(2019){Meyer}, {Scargle}, \& {Blandford}}]{Meyer2019}
{Meyer}, M., {Scargle}, J.~D., \& {Blandford}, R.~D. 2019, \apj, 877, 39

\bibitem[{{Nalewajko}(2013)}]{Nalewajko2013}
{Nalewajko}, K. 2013, \mnras, 430, 1324

\bibitem[{{Neronov} {et~al.}(2015){Neronov}, {Vovk}, \& {Malyshev}}]{Neronov}
{Neronov}, A., {Vovk}, I., \& {Malyshev}, D. 2015, Nature Physics, 11, 664

\bibitem[{{Norman} {et~al.}(2001){Norman}, {Charbonneau}, {McIntosh}, \&
  {Liu}}]{norman2001}
{Norman}, J.~P., {Charbonneau}, P., {McIntosh}, S.~W., \& {Liu}, H.-L. 2001,
  \apj, 557, 891

\bibitem[{{Oikonomou} {et~al.}(2021){Oikonomou}, {Petropoulou}, {Murase},
  {Tohuvavohu}, {Vasilopoulos}, {Buson}, \& {Santander}}]{Oikonomou2021}
{Oikonomou}, F., {Petropoulou}, M., {Murase}, K., {et~al.} 2021, \jcap, 2021,
  082

\bibitem[{{Olami} {et~al.}(1992){Olami}, {Feder}, \& {Christensen}}]{olami92}
{Olami}, Z., {Feder}, H. J.~S., \& {Christensen}, K. 1992, \prl, 68, 1244

\bibitem[{{Ostapenko} {et~al.}(2021){Ostapenko}, {Tarnopolski}, {{\.Z}ywucka},
  \& {Pascual-Granado}}]{Ostapenko2021MNRAS}
{Ostapenko}, O., {Tarnopolski}, M., {{\.Z}ywucka}, N., \& {Pascual-Granado}, J.
  2021, \mnras, 502, 2750

\bibitem[{{Oukacha} \& {Becherini}(2025)}]{Oukacha2025}
{Oukacha}, E. \& {Becherini}, Y. 2025, \aap, 700, A260

\bibitem[{{Pacciani}(2022)}]{Pacciani2022}
{Pacciani}, L. 2022, \aap, 658, A164

\bibitem[{{Peng} {et~al.}(2023){Peng}, {Hou}, {Zhang}, {Xue}, \&
  {Shu}}]{Peng2023}
{Peng}, F.-K., {Hou}, S.-J., {Zhang}, H.-M., {Xue}, R., \& {Shu}, X.-W. 2023,
  \mnras, 520, 5974

\bibitem[{{Resconi} {et~al.}(2009){Resconi}, {Franco}, {Gross}, {Costamante},
  \& {Flaccomio}}]{Resconi2009}
{Resconi}, E., {Franco}, D., {Gross}, A., {Costamante}, L., \& {Flaccomio}, E.
  2009, \aap, 502, 499

\bibitem[{{Rodrigues} {et~al.}(2021){Rodrigues}, {Garrappa}, {Gao}, {Paliya},
  {Franckowiak}, \& {Winter}}]{Rodrigues2021}
{Rodrigues}, X., {Garrappa}, S., {Gao}, S., {et~al.} 2021, \apj, 912, 54

\bibitem[{{Scargle} {et~al.}(2013){Scargle}, {Norris}, {Jackson}, \&
  {Chiang}}]{Scargle2013}
{Scargle}, J.~D., {Norris}, J.~P., {Jackson}, B., \& {Chiang}, J. 2013, \apj,
  764, 167

\bibitem[{{Shah} {et~al.}(2018){Shah}, {Mankuzhiyil}, {Sinha}, {Misra},
  {Sahayanathan}, \& {Iqbal}}]{Shah2018}
{Shah}, Z., {Mankuzhiyil}, N., {Sinha}, A., {et~al.} 2018, Research in
  Astronomy and Astrophysics, 18, 141

\bibitem[{{Sornette}(2004)}]{Sornette2004}
{Sornette}, D. 2004, {Critical phenomena in natural sciences: chaos, fractals
  selforganization and disorder : concepts and tools} (Springer)

\bibitem[{{Ulrich} {et~al.}(1997){Ulrich}, {Maraschi}, \& {Urry}}]{Ulrich1997}
{Ulrich}, M.-H., {Maraschi}, L., \& {Urry}, C.~M. 1997, \araa, 35, 445

\bibitem[{{Urry} \& {Padovani}(1995)}]{Urry1995}
{Urry}, C.~M. \& {Padovani}, P. 1995, \pasp, 107, 803

\bibitem[{{Verbeeck} {et~al.}(2019){Verbeeck}, {Kraaikamp}, {Ryan}, \&
  {Podladchikova}}]{Verbeeck}
{Verbeeck}, C., {Kraaikamp}, E., {Ryan}, D.~F., \& {Podladchikova}, O. 2019,
  \apj, 884, 50

\bibitem[{{Vercellone} {et~al.}(2009){Vercellone}, {Chen}, {Vittorini},
  {Giuliani}, {D'Ammando}, {Tavani}, \& {Donnarumma}}]{Vercellone2009}
{Vercellone}, S., {Chen}, A.~W., {Vittorini}, V., {et~al.} 2009, \apj, 690,
  1018

\bibitem[{{Vercellone} {et~al.}(2011){Vercellone}, {Striani}, {Vittorini},
  {Donnarumma}, {Pacciani}, {Pucella}, \& {Tavani}}]{Vercellone2011}
{Vercellone}, S., {Striani}, E., {Vittorini}, V., {et~al.} 2011, \apjl, 736,
  L38

\bibitem[{{Wagner} {et~al.}(2022){Wagner}, {Burd}, {Dorner}, {Mannheim},
  {Buson}, {Gokus}, {Madejski}, {Scargle}, {Arbet-Engels}, {Baack}, {Balbo},
  {Biland}, {Bretz}, {Buss}, {Elsaesser}, {Eisenberger}, {Hildebrand}, {Iotov},
  {Kalenski}, {Neise}, {Noethe}, {Paravac}, {Rhode}, {Schleicher}, {Sliusar},
  \& {Walter}}]{Wagner2022}
{Wagner}, S.~M., {Burd}, P., {Dorner}, D., {et~al.} 2022, in 37th International
  Cosmic Ray Conference, 868,
  \url{https://github.com/swagner-astro/lightcurves}

\bibitem[{{Wheatland}(2000)}]{Wheatland}
{Wheatland}, M.~S. 2000, \apjl, 536, L109

\bibitem[{{Yoshida} {et~al.}(2023){Yoshida}, {Petropoulou}, {Murase}, \&
  {Oikonomou}}]{Yoshida2023}
{Yoshida}, K., {Petropoulou}, M., {Murase}, K., \& {Oikonomou}, F. 2023, \apj,
  954, 194

\bibitem[{{Zhang} {et~al.}(2020){Zhang}, {Chen}, {Xiao}, {Cai}, \&
  {Fan}}]{Zhang2020}
{Zhang}, L., {Chen}, S., {Xiao}, H., {Cai}, J., \& {Fan}, J. 2020, \apj, 897,
  10

\end{thebibliography}
\end{document}